\documentclass[11pt,reprint,prfluids,aps,amsmath,amssymb,onecolumn,nofootinbib]{revtex4-2}
\pdfoutput=1

\usepackage{graphicx} 
\usepackage{xcolor}
\usepackage{booktabs}
\usepackage{longtable}
\usepackage[draft=false]{hyperref}
\hypersetup{colorlinks=true, linkcolor=blue, citecolor=blue, urlcolor=blue}
\usepackage{lineno}

\newcommand{\dt}[1]{\frac{\partial #1}{\partial t}}
\newcommand{\plr}[1]{\left(#1\right)}
\newcommand{\blr}[1]{\left[#1\right]}
\newcommand{\Rinv}{R_\rho^{-1}}
\newcommand{\er}{\mathbf{e}_r}
\newcommand{\disp}{\displaystyle}
\newcommand{\RaT}{Ra_T}
\newcommand{\dd}{\mathrm{d}}
\newcommand{\ddr}[1]{\frac{\dd #1}{\dd r}}
\newcommand{\Ylm}{Y_{\ell m}}
\newcommand{\vecr}{\mathbf{r}}

\newcommand{\tmean}{\varTheta}
\newcommand{\ximean}{\varXi}

\newcommand{\avg}[1]{\left\langle #1 \right\rangle}

\newcommand{\Nmax}{N_\mathrm{max}}
\newcommand{\Rinvc}{R_{\rho,c}^{-1}}

\def\mathsfbi#1{\boldsymbol{\mathsf{#1}}}

\newcommand{\hlap}{\nabla^2_H}
\newcommand{\dadt}{\frac{\partial }{\partial t}}
\newcommand{\secdadr}{\frac{\partial^2}{\partial r^2}}
\newcommand{\secddr}[1]{\frac{\dd^2 #1}{\dd r^2}}
\newcommand{\lm}{{\ell m}}

\newcommand{\dadtheta}{\frac{\partial}{\partial \theta}}
\newcommand{\secdadphi}{\frac{\partial^2 }{\partial \varphi^2}}
\newcommand{\fourdadr}{\frac{\partial^4 }{\partial r^4}}

\newcommand{\dadr}{\frac{\partial}{\partial r}}
\newcommand{\iu}{\mathrm{i}\mkern1mu}
\newcommand{\qual}{\mathcal{Q}}
\newcommand{\ReL}{Re_\mathcal{L}}
\newcommand{\omgpeak}{\widehat{\omega}_1}
\DeclareMathOperator*{\argmax}{argmax}
\newcommand{\primedsum}{\sideset{}{'}\sum}
\newcommand{\bcdot}{\bm{\cdot}}

\definecolor{DarkOrchid}{RGB}{153,50,204}

\newcommand{\pol}{\mathcal{S}}
\newcommand{\tor}{\mathcal{Z}}
\newcommand{\nsims}{37}

\def\vec#1{\ensuremath{\mathchoice{\mbox{\boldmath$\displaystyle#1$}}
{\mbox{\boldmath$\textstyle#1$}}
{\mbox{\boldmath$\scriptstyle#1$}}
{\mbox{\boldmath$\scriptscriptstyle#1$}}}}

\begin{document}


\title{A systematic study of semi-convection in the unit ball \\
       I. Internal gravity modes}


\author{Sonja Zhou Wahlgren}
\author{Thomas Gastine}
\author{Alexandre Fournier}
\affiliation{Université Paris Cité, Institut de physique du globe de Paris, CNRS, F-75005 Paris, France}


\date{\today}

\begin{abstract}
Semi-convection is a double-diffusive instability, 
driven by the unequal diffusion rates of heat and composition,
that occurs when a stabilizing compositional gradient opposes a destabilizing thermal 
gradient.
Depending on the inverse density ratio, which compares the compositional
to the thermal contribution to the density stratification, 
it gives rise either to oscillatory solutions 
in the form of internal gravity waves, or to staircases of well-mixed convective layers.
Most existing studies, however, rely on local Cartesian 
models. Here we use global numerical simulations to investigate 
semi-convection systematically in a non-rotating ball,  
a geometry relevant to
 the fluid cores of the gas giant planets.
In this first publication, we focus on the parameter range in which semi-convection 
takes the form of a mixture of internal gravity modes.
Conducting a linear stability analysis, we show that semi-convection in the ball sets in as an internal gravity mode confined near the outer boundary.  
As the thermal Rayleigh number $\RaT$ increases,
the spherical harmonic degree $\ell_c$ of the onset mode 
approaches the scaling $\ell_c \sim \RaT^{1/4}$, while its eigenfrequency tends toward $\Nmax$, the maximum value of the Brunt-Väisälä frequency.
In the nonlinear regime, once the local Reynolds number defined on the length scale of the 
most unstable gravity mode exceeds unity, the flow becomes dominated by large-scale, linearly
stable modes of degree $\ell=1$, which can account for over $50\%$ of the total kinetic 
energy.
Through the projection of the nonlinear simulation fields onto biorthogonal
sets of regular and adjoint eigenvectors, we attribute  the dominant kinetic
energy of those $\ell=1$ modes to a triadic resonance involving two
linearly unstable high-degree modes.
Exploiting the asymptotic properties of the diffusivity-free gravity modes in the 
large $\ell$ limit, we demonstrate that the eigenfrequency of the dominant $\ell=1$ mode 
scales as $\RaT^{-1/6}\Nmax$.
The range of inverse density ratios over which semi-convection occurs as a superposition of internal gravity modes 
shrinks with increasing $\RaT$. 
Below a critical inverse density ratio, the squared Brunt-Väisälä frequency turns negative 
near the center of the ball, triggering 
unstable  non-oscillatory convective modes. These modes nucleate a convective core that 
gradually grows and erodes the surrounding stratified envelope.

\end{abstract}


\maketitle



\section{Introduction}
Semi-convection, also referred to as oscillatory double-diffusive convection
(ODDC), can develop when an unstable thermal gradient is opposed by a
stabilizing compositional gradient, provided that heat and composition diffuse
at different rates
\citep{radko_double-diffusive_2013,garaud_double-diffusive_2018}.
This disparity is measured by the Lewis number $Le = \kappa_T/\kappa_C$,
where $\kappa_T$ and $\kappa_C$ denote the thermal and compositional
diffusivities, respectively. In the situations of interest here, heat diffuses faster than
composition and $Le>1$.
The relative importance of the stabilizing compositional and destabilizing
thermal contributions to the density gradient is measured by the inverse
density ratio
\begin{equation}
  \Rinv \equiv \frac{\alpha_C \left|\nabla C\right|}{\alpha_T \left|\nabla T\right|},
  \label{eq:Rinv_intro}
\end{equation}
where $T$ is the temperature, $C$ the concentration in light elements, and
$\alpha_T$ and $\alpha_C$ the thermal and compositional expansion
coefficients.

Such a configuration is likely to occur in the interiors of the gas giants
Jupiter and Saturn \citep[see][for a recent review]{helled_stevenson_2024}.
This possibility came to the fore in the wake of the {\sl Juno} and
{\sl Cassini} missions, whose gravity measurements point to an extended
dilute core in Jupiter
\citep{wahl_comparing_2017,debras_new_2019,stevenson_jupiters_2020}
and to a diffuse, stably stratified core in Saturn, whose extent is further
constrained by ring seismology
\citep{mankovich_diffuse_2021,fortney_saturns_2023}.
In such dilute cores, the stabilizing compositional gradient competes with the
destabilizing thermal gradient sustained by the secular cooling of the planet.
Semi-convection may therefore have affected, and may still affect, the
transport of heat and mass in the deep interiors of these planets, with
consequences on their long-term evolution.

Since it also occurs in the Earth's oceans, where thermohaline staircases
were observed in the Arctic \citep{neal1969}, semi-convection has received considerable
attention since the pioneering theoretical and experimental works of the
1960s \citep{walin1964note,veronis1965finite,turner68,Baines1969}.
\citet{radko_double-diffusive_2013} provides a thorough review of this body of
work.
Theory and laboratory experiments have since been complemented by direct
numerical simulations, performed for the most part in local Cartesian
geometries, either two-dimensional
\citep{zaussinger_spruit_2013,fuentes_penetration_2020,fuentes_layer_2022}
or three-dimensional
\citep{rosenblum_turbulent_2011,mirouh_new_2012,wood_new_2013,moll2016new,moll_effect_2017,yang2022,fuentes_evolution_2024}.

In the absence of an imposed background shear, linear stability analysis in
unbounded planar geometry with uniform background gradients shows that
semi-convection develops when
\begin{equation}
  1 < \Rinv < \frac{Pr + 1}{Pr + Le^{-1}},
  \label{eq:range_intro}
\end{equation}
where $Pr = \nu/\kappa_T$ is the Prandtl number and $\nu$ is the kinematic
viscosity \citep{walin1964note,Baines1969}.
The instability is oscillatory and takes the form of internal gravity waves
whose amplitude grows in time. For $\Rinv < 1$, the compositional gradient is too weak to stabilize the
fluid, which undergoes overturning convection.
Above the upper bound of Eq.~\eqref{eq:range_intro}, the fluid is linearly
stable, meaning that infinitesimal perturbations about the 
conductive state decay.
Depending on the values of $Pr$ and $Le$, finite-amplitude perturbations may still sustain a flow 
above this bound, giving rise to a subcritical branch of semi-convection \citep{huppert1976nonlinear,proctor81}.

Beyond onset, local simulations have revealed two distinct nonlinear regimes
\citep{rosenblum_turbulent_2011,mirouh_new_2012}.
The most spectacular one is the layered regime, in which semi-convection
organizes into a staircase of well-mixed convective layers
separated by sharp diffusive interfaces, reminiscent of those observed in the
Arctic Ocean.
All other parameters being equal, layers form in the lower part of the
instability range~\eqref{eq:range_intro}, for values of $\Rinv$ close to unity, where the thermal
driving is strongest.
At more modest driving, closer to the upper bound of Eq.~\eqref{eq:range_intro}, no layers emerge, and the flow takes the form of a
mixture of large-scale internal gravity waves subject to nonlinear interactions.
\citet{moll2016new} termed this regime ``non-layered'' and, completing the
initial analysis of \citet{mirouh_new_2012}, showed with triply periodic
simulations in a cubic domain that its turbulent transport is weak. 
Interesting dynamics nevertheless take place, in which the nonlinear interactions between the 
waves appear to drive an inverse energy cascade.
Once a statistically stationary state has been reached, most of the energy becomes 
concentrated in a few dominant gravity modes. They typically span the entire domain 
horizontally, and have a vertical wavelength much larger than the scale
of the primary instability, regardless of the aspect ratio 
or the domain size. 
Interestingly, they also observed the growth of large-scale horizontal shear
flows, with a vertical wavelength set by the size of the domain, which are not
directly excited by the primary instability.
The shear grows in episodic bursts at the expense of the waves, and then
decays viscously, which allows the waves to grow again.

Global semi-convective simulations in spherical geometry remain scarce, and have
mostly focused on the layered regime. \citet{monville_rotating_2019} computed 
the linear onset of semi-convection in
a rotating full sphere, complemented by a single nonlinear simulation.
\citet{fuentes25} studied the formation and merging of layers in
non-rotating and rotating full spheres, restricting $\Rinv$ to
the lower part of the instability range, within the layered regime.
\citet{pruzina2025planetary} and \citet{pruzina2026semi} 
showed that, in rotating spherical
shells, layers eventually merge into either a fully convective shell or a
convective region overlain by a stably stratified layer, the former being
able to sustain dynamo action.
 Exploring the whole instability range in rotating shells, \citet{pruzina2026semi}
also found that close to onset no layers form and the flow reduces to a
small-amplitude, weakly nonlinear response, in which no large-scale shear
was reported.
The waves underlying these dynamics were not characterized further.

Our goal is to study semi-convection in global spherical geometry, starting
from the simplest possible setup: a non-rotating Boussinesq fluid contained in
a ball, destabilized by extracting heat through its outer surface and
stabilized by injecting a flux of light material across the same boundary.
In this first paper, we focus on the regime closest to onset, namely the
non-layered regime studied by \citet{moll2016new} in local Cartesian
geometry.

The paper is organized as follows.
Section~\ref{sec:model} introduces the model, the numerical methods, the
diagnostics, and the parameter coverage of our simulations.
Section~\ref{sec:results} presents our results: we first characterize the
linear onset of the oscillatory instability, then analyze
the weakly nonlinear dynamics of the internal gravity modes, which we
interpret in terms of triadic resonances. We examine how
this dynamics varies with thermal forcing, up to the eventual
 triggering of convective motions.
We discuss our findings and conclude in \S~\ref{sec:conclu}.
Appendices contain the list of simulations, the linearized equations and
their adjoint formulation, and the analytical derivation of the
diffusivity-free internal gravity modes in the unit ball.

\section{Model and methods}
\label{sec:model}
\subsection{Governing equations}
We consider a 3D non-rotating full sphere of radius $R$ and volume $\mathcal{V}$ filled with a Boussinesq fluid, employing spherical coordinates $(r,\theta,\varphi)$ for the radius, colatitude, and longitude. The system is described by the velocity field $\mathbf{u}=(u_r,u_\theta,u_\varphi)$, the non-hydrostatic pressure perturbation $p'$, the density $\rho$, the temperature $T$, and the concentration of light material $C$. Under the Boussinesq approximation, 
we adopt the following linear equation of state
\begin{equation}\label{eq:EOS_BA}
    \frac{\rho}{\rho_0} = 1 - \alpha_T (T - T_0) - \alpha_C (C - C_0),
\end{equation}
where $\rho_0, T_0$ and $C_0$ are reference values, and $\alpha_T$ and $\alpha_C$ are the thermal and compositional expansion coefficients. 
The fluid is further characterized by its constant kinematic viscosity~$\nu$, thermal and compositional diffusivities $\kappa_T$ and 
$\kappa_C$ and specific heat capacity $c_p$. Semi-convection is driven at the outer boundary by imposing an outgoing thermal heat flux $\mathcal{Q}_T$ and an incoming compositional flux of light material $\mathcal{Q}_C$.

We non-dimensionalize the Navier–Stokes equations using the outer radius $R$ as the length scale, 
the viscous diffusion time $\tau_\nu = R^2/\nu$ as the time scale, and scale temperature and composition by $\mathcal{Q}_T R / (\kappa_T\rho_0 c_p)$ and $-\mathcal{Q}_C R / (\kappa_C\rho_0)$, respectively.
Gravity varies linearly with radius, with the reference value $g_0$ being chosen at the outer boundary. 
In the following, temperature and composition are decomposed into motionless conducting states $(T_c,C_c)$ and perturbations $(\vartheta,\xi)$ such that
\begin{equation}
    T(r,\theta,\varphi,t)=T_c(r)+\vartheta(r,\theta,\varphi,t), \ 
    C(r,\theta,\varphi,t)=C_c(r)+\xi(r,\theta,\varphi,t)\,.
\end{equation}
The resulting dimensionless conservation equations for mass, momentum, temperature and composition perturbations then read
\begin{subequations}\label{eq:syst_adim}
\begin{align}
     \nabla \bcdot \mathbf{u} &= 0 \;, \\
     \dt{\mathbf{u}} + (\mathbf{u}\bcdot\nabla)\mathbf{u} &= -\nabla p' + \frac{\RaT}{Pr}\plr{ \vartheta+ \Rinv\xi} g\er + \nabla^2 \mathbf{u}  \;, \\
     Pr \blr{ \disp\dt{\vartheta} + (\mathbf{u}\bcdot\nabla)(T_c+\vartheta)}  &= \nabla^2 \vartheta \;, \label{eq:heat_eq}\\
     Pr Le \blr{ \disp\dt{\xi} + (\mathbf{u}\bcdot\nabla)(C_c+\xi)} &= \nabla^2 \xi\;, 
\end{align}
\end{subequations}
where $g=r$ is the dimensionless gravity and $\er$ is the unit vector in the radial
direction. The dimensionless conductive profiles of the motionless state are expressed by
\begin{equation}
T_c(r)=-C_c(r)=\dfrac{1}{2}\left(1-r^2\right)\,.
\label{ref:cond}
\end{equation}
The above set of equations is governed by four control parameters defined by
\begin{equation}\label{eq:control_parameters}
    \RaT = \frac{\alpha_T g_0\mathcal{Q}_T R^4}{\kappa_T^2\nu \rho_0 c_p} \;, \quad
    Pr = \frac{\nu}{\kappa_T}\;, \quad
    Le = \frac{\kappa_T}{\kappa_C}\;, \quad
    \Rinv =c_p \left|\frac{\kappa_T \alpha_C \mathcal{Q}_C}{\kappa_C \alpha_T \mathcal{Q}_T}\right| .
\end{equation}
At the outer radius $r=1$, we assume no-slip and impenetrable mechanical boundary conditions and fixed fluxes for temperature and composition, which yield
\begin{equation}\label{eq:BC_adim}
    \mathbf{u}(r=1, \theta, \varphi) = \mathbf{0}\;,  \quad 
    \disp \left. \dfrac{\partial \vartheta}{\partial r}\right\vert_{r=1} = 0 \;, \quad
    \disp \left. \dfrac{\partial \xi}{\partial r} \right\vert_{r=1} = 0 \;. 
\end{equation}
Regularity conditions are imposed at $r=0$  to 
 allow fluid to flow through the sphere center and to 
ensure that scalar fields remain finite and smooth there 
\citep[see e.g.][]{Bayliss07,alvan_theoretical_2014}.

\subsection{Numerical methods}
\label{subsec:numerical_models}

We apply a pseudo-spectral method to the system~\eqref{eq:syst_adim} supplemented by the boundary conditions \eqref{eq:BC_adim}, as implemented in the high-performance open source code \texttt{MagIC}\footnote{\protect\url{https://github.com/magic-sph/magic}.} \citep{wicht_inner-core_2002,lago_magic_2021}.
This code has passed full-sphere hydrodynamic and magnetohydrodynamic benchmarks \citep{marti_full_2014,Lecoanet2019}
and reproduces double-diffusive reference solutions in a spherical shell \citep{breuer_thermochemically_2010}.

The solenoidal velocity vector $\mathbf{u}$ is
described as the sum of its poloidal and toroidal components $
\mathbf{u}_P$ and $\mathbf{u}_T$,
\begin{equation}\label{eq:pol_tor_decomp}
    \mathbf{u} = \mathbf{u}_P + \mathbf{u}_T =
                \nabla \wedge \nabla \wedge ( \pol \vecr ) + \nabla \wedge (\tor \vecr) \;,
\end{equation}
where $\pol$ and $\tor$ 
denote the poloidal and toroidal scalar potentials, respectively.%
\footnote{\texttt{MagIC} uses the unit vector $\er$ instead of $\vec{r}$
in~\eqref{eq:pol_tor_decomp}, so that its poloidal and toroidal potentials
are $r\pol$ and $r\tor$. The present choice, for which the radial operators
take the form of the spherical Laplacian, simplifies the derivation of the
adjoint problem (Appendix~\ref{sec:appendix_adjoint}) and directly yields spherical
Bessel functions $j_\ell$ as diffusivity-free eigenfunctions
(Appendix~\ref{appendix:inviscid_modes}).}
 The four scalar fields $\pol$, $\tor$, $\vartheta$ and $\xi$ are expanded onto fully normalized spherical harmonics  $\Ylm(\theta, \varphi)$ of degree $\ell$ and azimuthal wavenumber $m$, up to degree and order $\ell_\mathrm{max}$.
Spherical harmonics transforms
 are computed using the \texttt{SHTns} library\footnote{\protect\url{https://gricad-gitlab.univ-grenoble-alpes.fr/schaeffn/shtns}.} \citep{schaeffer_efficient_2013}.

Following \cite{monville_rotating_2019},
numerical instabilities susceptible to occur near the sphere center are suppressed by reducing 
the angular resolution with decreasing radius according to 
\begin{equation}
\ell_\text{tr}(r) = \min\left(\ell_\text{max},\ 1 +\sqrt{\dfrac{r}{r_\text{cut}}} \ell_\text{max}\right),
\end{equation}
where $r_\text{cut} = 0.1$ \citep[see also][for a similar strategy]{alvan_theoretical_2014}. 
In the radial direction, we adopt a second-order finite difference scheme consisting of $n_{r, \text{max}}$ 
grid points.

The discretized set of equations is advanced in time using a third order 
semi-implicit backwards differentiation scheme (\texttt{SBDF3}) 
 \citep{ascher1995} 
which handles the nonlinear and buoyancy terms
explicitly and the diffusive effects implicitly. To ensure an accurate treatment of gravity waves, 
we follow \citet{Brown12} and force the time step size to be smaller than a thirtieth 
of the  Brunt--Väisälä period $\tau_\text{BV}=2\pi /N_\text{max}$, where the maximum Brunt--Väisälä frequency
 $\Nmax$ is  given by Eq.~\eqref{eq:bv_max} below. 
Details of the algorithm and its numerical implementation in \texttt{MagIC} can be found in e.g. \cite{glatzmaier_jcp_1984,christensen_treatise_2015,lago_magic_2021}.

\subsection{Diagnostics}
\label{subsec:diagnostics}

In the following, we adopt triangular brackets for spatial averages and overbars for temporal averages, defined
for any function $f(\vecr, t)$ by 
\begin{equation}\label{eq:surf_vol_avg}
    \avg{f}_S(r,t) = \frac{1}{4 \pi}\int_S
    f(\vecr, t)\dd S, \ 
    \avg{f}_\mathcal{V}(t) = \frac{1}{\mathcal{V}}\int_0^1\int_S f(\vecr, t) r^2 \dd r\dd S, \ 
        \overline{f}(\vecr) = \frac{1}{\Delta t} \int_{t_0}^{t_0+\Delta t} f(\vecr,t) \dd t.
\end{equation}
In the above expressions, 
 $S$ denotes the unit sphere, with
$\dd S=\sin\theta\,\dd\theta\,\dd\varphi$ the element of solid angle, such
that $\avg{f}_S$ is the average of $f$ over the spherical surface of
radius~$r$;
$\mathcal{V}=4\pi/3$ is the  volume of the unit ball, while time-averaging runs over the interval $[t_0,t_0+\Delta t]$.
 Using these definitions, we introduce the time-averaged, spherically symmetric temperature and composition profiles by
\begin{equation}
\tmean(r)\equiv  T_c+\langle\overline{\vartheta}\rangle_S, \quad
\ximean(r)\equiv C_c+\langle \overline{\xi}\rangle_S\,.
\label{eq:mean_state}
\end{equation}
The mean  density profile is accordingly expressed by
\begin{equation}\label{eq:density_adim}
\varrho(r) = -\dfrac{\RaT}{Pr}\left( \tmean+\Rinv \ximean  \right)
= -\dfrac{2\varrho_\text{max}}{\Rinv-1}\left( \tmean+\Rinv \ximean  \right)
\,,
\end{equation}
where $\varrho_\text{max}$ is the maximum density of the conducting state reached at the sphere center, expressed by 
\begin{equation}
 \varrho_\text{max}=\dfrac{1}{2}\dfrac{\RaT}{Pr}\left(\Rinv-1\right)\,.   
\end{equation}
The corresponding squared dimensionless Brunt-Väisälä frequency  then reads
\begin{equation}\label{eq:bv_freq_adim}
    N^2(r) = -g\dfrac{\dd \varrho}{\dd r}= r \frac{\RaT}{Pr} \plr{ \ddr{\tmean} + \Rinv \ddr{\ximean}} = \disp\frac{r N^2_\mathrm{max}}{\Rinv-1}
        \plr{\ddr{\tmean} + \Rinv \ddr{\ximean} } \;,
\end{equation}
where
$\Nmax$ denotes the maximum frequency at the boundary $r=1$:
\begin{equation}\label{eq:bv_max}
    N^2_\text{max} = \frac{\RaT}{Pr}\plr{ \Rinv - 1} \;.
\end{equation}
Transport of heat and composition are respectively quantified by the Nusselt and Sherwood numbers $Nu$ and $Sh$, defined by \citep[see e.g.][]{goluskin_internally_2016}
\begin{equation}\label{eq:nuss_sherwood}
    Nu^{-1}(t) \equiv 1+\frac{\langle\vartheta \rangle_S(r=1,t)-\langle\vartheta \rangle_S(r=0,t)}{T_c(r=1) - T_c(r=0)},\ 
    Sh^{-1}(t) \equiv 1+\frac{\langle\xi \rangle_S(r=1,t)-\langle\xi \rangle_S(r=0,t)}{C_c(r=1) - C_c(r=0)}\,.
\end{equation}
The root-mean-square flow velocity is expressed by the Reynolds number 
\begin{equation}
Re\equiv \sqrt{2 \overline{E_K}},\quad
E_K(t) =\dfrac{1}{2} \left \langle \mathbf{u}^2\right \rangle_\mathcal{V}\,.
\label{eq:Re}
\end{equation}
The kinetic energy can be split among spherical harmonic degrees $\ell$, and
each degree into its poloidal and toroidal parts, 
\begin{equation}
\label{eq:pol_energy}
    E_K(t) = \sum_\ell E_K^\ell(t)
     = \sum_\ell \left[ E_P^\ell(t)+ E_T^\ell(t) \right] 
     = \dfrac{1}{\mathcal{V}}\sum_\ell\int_{0}^1 \left[\mathcal{E}^\ell_P(r, t)+\mathcal{E}^\ell_T(r,t)\right] r^2 \dd r\,,
\end{equation}
where the poloidal and toroidal kinetic energy of degree $\ell$ at radius $r$ are respectively expressed by
\begin{equation}
\label{eq:pol_energy_density}
    \mathcal{E}^\ell_P(r, t)\equiv \frac{\ell(\ell+1)}{2r^2} 
    \sum_{m=-\ell}^\ell  \blr{ \ell(\ell+1) \left| \pol_\lm(r, t) \right|^2 +
            \left| \frac{\partial (r \pol_\lm) }{\partial r}(r, t) \right|^2 }\,,
\end{equation}
and
\begin{equation}
\mathcal{E}^\ell_T(r,t)\equiv \dfrac{\ell(\ell+1)}{2} \sum_{m=-\ell}^\ell \left| \tor_\lm(r, t) \right|^2\,.
\end{equation}


\subsection{Parameter coverage}
\label{subsec:param_coverage}

In order to mitigate the numerical cost of this study, we fix the
values of $(Pr,Le)$ to $(0.3,10)$, a combination of parameters already employed by
\cite{monville_rotating_2019} and \cite{guervilly_fingering_2022}.
For these values, the upper bound of the planar instability
range~\eqref{eq:range_intro} is $\Rinv = 13/4$. 
 In this study, we explore the $(\Rinv,\RaT)$ plane by varying
 $\RaT$ between $10^7$ and $10^{11}$ and $\Rinv$ between $2$ and $13/4$. In total, we have computed $\nsims$ simulations 
whose properties are listed in Appendix~\ref{sec:master_table},
 with a spatial resolution spanning $n_{r, \mathrm{max}} \in [192,640]$
 and $\ell_\text{max} \in [64,256]$.
 
Semi-convection can undergo sequences of bifurcations between oscillatory and non-oscillatory branches \citep{veronis68,huppert1976nonlinear}. Depending on the values of $Pr$ and $Le$, both states can coexist for identical control parameters, yielding bistability and hysteresis phenomena \citep{huppert1976nonlinear,proctor81}. 
Because internal gravity modes are the primary focus of this work,
most simulations were initialized with a random thermo-compositional perturbation of weak amplitude with $|\vartheta|\sim|\xi| < 10^{-5}$ and integrated until reaching a statistically steady state. To shorten the transient phase, some of the most computationally demanding configurations were computed by continuing converged solutions with nearby parameters. Whether bistable states or a subcritical convective branch exist in the ball 
(see \citet{zaussinger_spruit_2013} for such a branch reached
from finite-amplitude initial conditions in the plane layer) 
has hence not been examined in this study and is left for 
future work. 



\section{Results}
\label{sec:results}
\subsection{Onset of oscillatory instability}
\label{sec:onset}

We begin our analysis by characterizing the onset of the oscillatory double-diffusive instability in the full sphere. 
We linearize Eqs.~\eqref{eq:syst_adim} about the motionless conductive state, retaining only terms that 
are linear in $\pol$, $\vartheta$, and $\xi$. 
The linear equations are derived in Appendix~\ref{appendix:lin_eq}, where we
show that they do not involve the toroidal field $\tor$ and that they are independent of 
the azimuthal order $m$. Seeking solutions of the form
$\blr{\widehat{\pol}_{\ell}, \widehat{\vartheta}_{\ell}, \widehat{\xi}_{\ell}}(r) \exp{(\lambda_\ell t)}$
and discretizing in radius, we obtain the generalized eigenvalue problem
\begin{equation}
    \mathsfbi{A}_\ell \mathbf{\Psi}_\ell = \lambda_\ell \mathsfbi{B}_\ell \mathbf{\Psi}_\ell \;,
\label{eq:generalised_eigv_prob}
\end{equation}
where $\mathbf{\Psi}_\ell = [\widehat{\pol}_{\ell}, \widehat{\vartheta}_{\ell}, \widehat{\xi}_{\ell}]^T$ 
is the state vector and the matrices 
$\mathsfbi{A}_\ell$ and $\mathsfbi{B}_\ell$ depend on $\ell$ and on the control parameters. 
For each value of $\ell$, the eigenvalues form a discrete set, characterized by their radial order $n$, related to the number 
$n_\mathrm{nodes}$  
of zero-crossings of $\widehat{\pol}_\ell(r)$ by $n_\mathrm{nodes} = n - 1$.
We denote the complex eigenvalue corresponding to any $(\ell,n)$ pair by $\lambda_{\ell, n} = \sigma_{\ell,n} + \iu \omega_{\ell, n}$, with $\sigma_{\ell,n}$ the growth rate and $\omega_{\ell, n}$ the angular frequency. 
The corresponding eigenvectors are labeled accordingly by introducing the second subscript $n$, i.e. $\mathbf{\Psi}_{\ell,n} = [\widehat{\pol}_{\ell,n}, \widehat{\vartheta}_{\ell,n}, \widehat{\xi}_{\ell,n}]^T$.

\begin{figure*}
    \centering
    \includegraphics[width=0.99\linewidth]{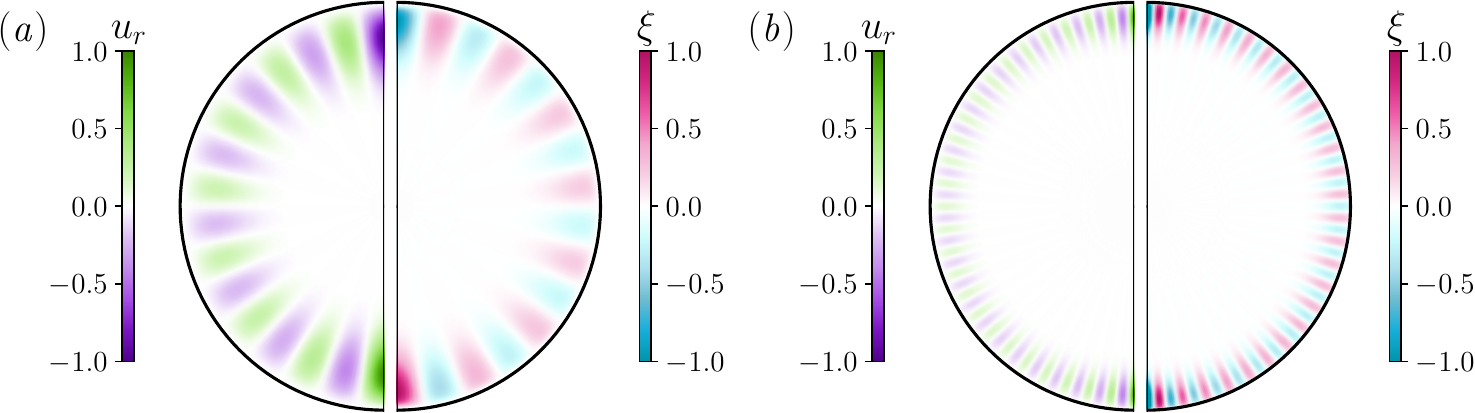}
    \caption{Radial velocity $u_r$ and composition perturbation $\xi$ of the critical onset gravity mode displayed in a meridional plane, for
    two values of the thermal Rayleigh number $\RaT$:
    (\textit{a}) $\RaT = 10^7$ for which the critical parameters are $\ell_c = 15$, $\omega_c / \Nmax = 0.76$, $\Rinvc = 2.690$;
    (\textit{b}) $\RaT = 10^9$ for which $\ell_c = 52, \omega_c / \Nmax= 0.88$ and $\Rinvc = 2.992$. 
    The modes are shown for $m=0$. 
    The scales are arbitrary.
    }
    \label{fig:lin_thd_mercut}
\end{figure*}

The generalized eigenvalue problem \eqref{eq:generalised_eigv_prob} is solved 
using the Linear Solver Builder ({\tt LSB}) code by \citet{valdettaro_convergence_2006}.
 For a given $\RaT$, we determine the critical inverse density ratio $\Rinvc \equiv \max\limits_{\ell}(\Rinv)$
such that $\sigma_{\ell, n} = 0$,
 and find the spherical harmonic degree $\ell_c$ and angular frequency $\omega_c = \mathfrak{Im}(\lambda_{\ell, n})$
 that complete the characterization of the critical mode.
Figure~\ref{fig:lin_thd_mercut} shows the radial velocity and perturbation of composition
in the meridional plane for the onset mode for $\RaT = 10^7$ and $\RaT = 10^9$. 
In practice,  these fields are reconstructed from the eigenvectors using
$u_r = \ell_c(\ell_c+1)r^{-1}\mathfrak{Re}\blr{\widehat{\pol}_{\ell_c,1}(r) }Y_{\ell_c 0}(\theta)$ and
$\xi = \mathfrak{Re}\blr{\widehat{\xi}_{\ell_c,1}(r) }Y_{\ell_c 0}(\theta)$.
 The onset mode takes the form of an internal gravity mode of radial order $n=1$
confined in the vicinity of the boundary where the destabilizing heat flux is imposed.
In Appendix~\ref{appendix:inviscid_modes}, we compare the radial structure of these modes with
those obtained in the case of diffusivity-free unit ball, which can be conveniently expressed
in terms of spherical Bessel functions of the first kind.
In this diffusivity-free limit, it is worth noting that the internal gravity modes are neutral, i.e. $\sigma_{\ell, n}=0$; consequently, they cannot be used to characterize the onset of the semi-convective instability.
Figure~\ref{fig:comp_onset} in Appendix~\ref{appendix:inviscid_modes} illustrates the good match between the exact eigenfunctions computed with {\tt LSB} and the analytical solution in the diffusivity-free limit.
For our choice of diffusive control parameters $(Pr,Le)$, the study of those ideal modes 
should therefore prove useful when assessing the asymptotic behavior of our system. 

Comparing Fig.~\ref{fig:lin_thd_mercut}(\textit{a}) with Fig.~\ref{fig:lin_thd_mercut}(\textit{b}) reveals that upon increasing $\RaT$, both the radial and meridional extents of the critical onset mode decrease.
Accordingly,  the critical spherical harmonic degree $\ell_c$ increases from $\ell_c = 15$ at $\RaT = 10^7$ to $\ell_c = 52$ at $\RaT = 10^9$.

\begin{figure*}
    \centering
    \includegraphics[width=\linewidth]{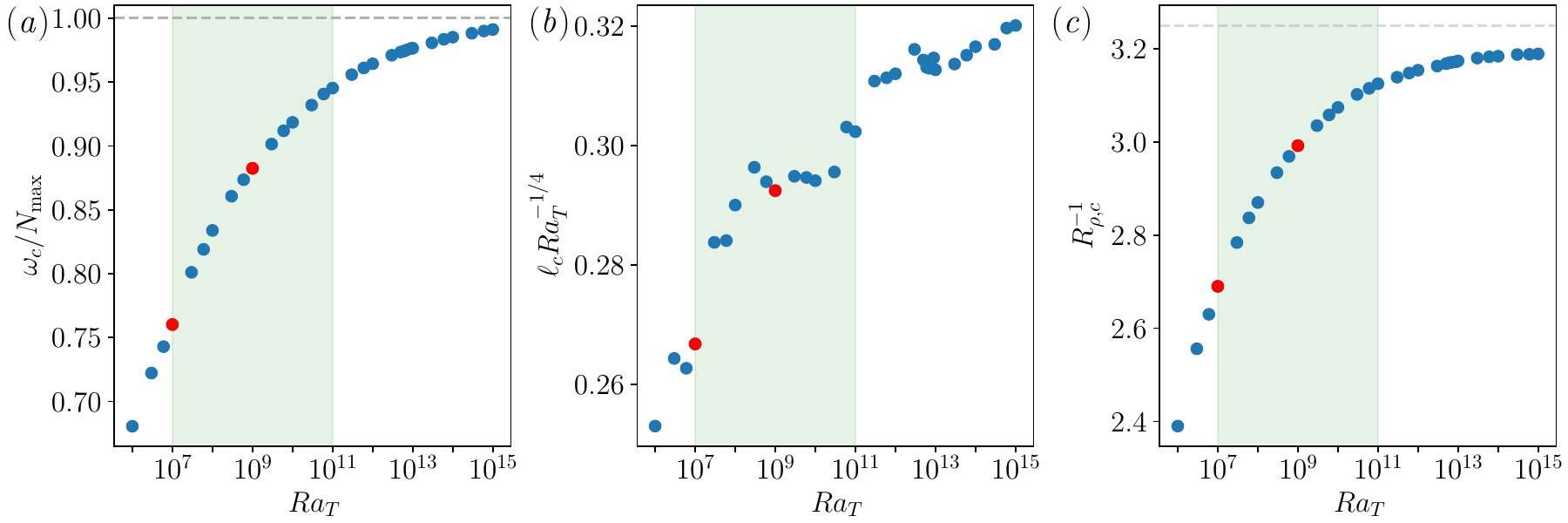}
    \caption{(\textit{a}) Critical dimensionless angular frequency $\omega_c / \Nmax$ as a function of the
    thermal Rayleigh number $\RaT$. 
    (\textit{b}) Compensated scaling of the critical spherical harmonic degree $\ell_c\,\RaT^{-1/4}$ as a function of $\RaT$.
    (\textit{c}) Critical inverse density ratio $\Rinvc$ as a function of $\RaT$.
    In the three panels, the red dots highlight the cases displayed in Fig.~\ref{fig:lin_thd_mercut}.
    The gray dashed lines in (a) and (c) respectively correspond to $\omega_c = \Nmax$ and $\Rinvc=13/4$. The green vertical spans show the range of $\RaT$ where we perform nonlinear simulations.
    }
    \label{fig:scalings_seuil}
\end{figure*}

We conduct a systematic linear stability analysis for $\RaT$ ranging from $10^6$ to $10^{15}$
to examine the asymptotics of the onset of semi-convection in the sphere.
To highlight the comparison with the planar behavior, Fig.~\ref{fig:scalings_seuil} shows the critical eigenfrequency
$\omega_c$ and degree $\ell_c$ compensated by their asymptotic scalings $\omega_c \sim \Nmax$ and $\ell_c \sim \RaT^{1/4}$ obtained in unbounded planar geometry with a constant Brunt-Väisälä frequency \citep{veronis1965finite,Baines1969} (panels \textit{a} and \textit{b}), alongside $\Rinvc$ as a function of $\RaT$.
With increasing $\RaT$, each quantity is found to gradually approach the asymptotic behavior.

The analytical dispersion relation for the neutral internal gravity modes derived in the diffusivity-free limit can be used to further characterize the evolution of $\omega_c$ with $\RaT$ (Fig.~\ref{fig:scalings_seuil}\textit{a}).
The eigenfrequencies $\omega^B_{\ell, n}$ in the diffusivity-free problem depend on the degree $\ell$ and on the $n$-th root 
$\alpha_{\ell,n}$ of the spherical Bessel function of the first kind $j_\ell$.
At onset of the semi-convective instability, the roots of these functions serve as a good approximation of the modes obtained when solving the full linear stability problem \eqref{eq:generalised_eigv_prob}, with the $n$-th root corresponding to the radial order $n$ of the latter. To illustrate the validity of this approximation, Fig.~\ref{fig:comp_cond_bess} in the Appendix~\ref{appendix:inviscid_modes} shows a comparison between the exact eigenfrequencies and their diffusivity-free counterparts for a configuration with $\RaT=10^9$ and $\Rinv=2.992$ for $n\in[1,9]$. The relative frequency difference is found to increase with the radial order, it stays below $1\%$ for $n=1$ for all degrees, while it can reach almost $10\%$ at $n=9$. 
Since the onset mode always corresponds to the fundamental mode, 
$n=1$, at the degree $\ell = \ell_c$, a good approximation of the frequency of the critical onset mode is expressed by
\begin{equation}\label{eq:disp_relat}
   \omega_c \approx \omega^B_{\ell_c, 1} = \dfrac{\sqrt{\ell_c (\ell_c+1)}\Nmax}{\alpha_{\ell_c, 1}}, \quad \mbox{ where } j_{\ell_c}(\alpha_{\ell_c, 1})=0 \;.
\end{equation}
Whenever $\RaT > 10^{11}$, the critical degree already exceeds $100$, which enables using the asymptotic expansion of the first zero of the spherical Bessel function of the first kind
$\alpha_{\ell_c, 1} \approx \ell_c + 1/2$, see \eqref{eq:watson}, \citep[][]{Olver51}.
According to the dispersion relation \eqref{eq:disp_relat}, the eigenfrequencies thus tend toward $\Nmax$ when $\ell_c \gg 1$.

Figure~\ref{fig:scalings_seuil}(\textit{b}) reveals a complex, non-monotonic behavior for the critical wavenumber. Yet, these fluctuations remain small since the compensated wavenumber $\ell_c \RaT^{-1/4}$ only varies from $0.26$ to $0.32$ over nine 
decades of $\RaT$.
The convergence towards the planar wave
solutions for increasing $\RaT$ can be well understood when looking at the structures of the critical modes (Fig.~\ref{fig:lin_thd_mercut}). Upon increasing $\RaT$,
the perturbations are gradually confined to a shallower fluid region where the effects of curvature and variable gravity become limited.
However, within the range of thermal Rayleigh numbers considered in the nonlinear 3D simulations (green spans in Fig.~\ref{fig:scalings_seuil}),
we can notice an important departure to the unbounded planar behavior.
The instability domain for instance shrinks by nearly $20\%$ for $\RaT = 10^7$
as compared to the asymptotic value of $\Rinvc = 13/4$ (Fig.~\ref{fig:scalings_seuil}\textit{c}).

\subsection{Weakly nonlinear dynamics}
\begin{figure*}
    \centering
    \includegraphics[width=\linewidth]{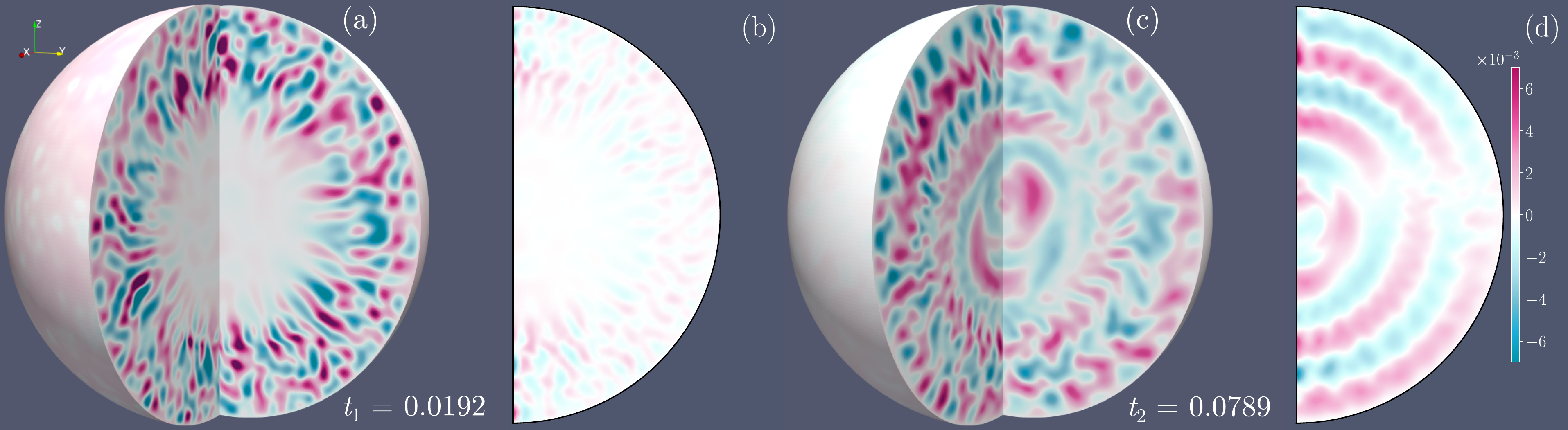}
    \caption{Snapshots of the composition fluctuations about the spherically symmetric mean 
    $\xi'=\xi-\langle \xi \rangle_S$  during the exponential growth of the instability (time $t_1$, panel \textit{a}) and at the statistically-steady state (time $t_2$, panel \textit{c}) for a simulation with $\RaT = 10^9$ and $\Rinv = 2.75$.
    Panels (\textit{a}) and (\textit{c}) show the 3D structure while panels (\textit{b}) and (\textit{d}) show the $\varphi$-averaged axisymmetric field in a meridional plane.}
    \label{fig:igm_configs}
\end{figure*}

On increasing supercriticality,
a growing number of internal gravity modes (IGMs henceforth) become linearly unstable.
Figure~\ref{fig:igm_configs} shows snapshots of fluctuations of chemical composition 
$\xi' \equiv \xi - \langle \xi \rangle_S$ at two different instants for a simulation with $\RaT = 10^9$ and $\Rinv = 2.75$ for which $\Rinvc = 2.992$.
For this parameter combination, linearly unstable gravity modes range from $\ell = 3$ up to $\ell = 82$ with 
the fastest growing (FG henceforth) mode being $(\ell = 61, n=1)$, where the latter has been defined by
\begin{equation}\label{eq:ell_FG}
\left( \ell_\text{FG},n_\text{FG} \right)= \argmax_{\ell,n} \sigma_{\ell,n}\,.
\end{equation}
Figures~\ref{fig:igm_configs}(\textit{a}) and ~\ref{fig:igm_configs}(\textit{b})
correspond to the beginning 
of the simulation, at $t_1 = 0.0192$, which roughly corresponds to seven characteristic rise times of the fastest growing mode, $\sigma^{-1}_{61,1}$.
Similarly to Fig.~\ref{fig:lin_thd_mercut}(\textit{b}), the fluctuations are stronger in the upper half of the sphere, reflecting the fact that the gravity modes with the largest growth rates are confined in the external fluid regions.
 Figures~\ref{fig:igm_configs}(\textit{c}) and \ref{fig:igm_configs}(\textit{d}) show the fluctuations of chemical composition at a later stage of the simulation, once the system has reached a saturated state.
In contrast to the earlier stage of the simulation, the fluctuations now 
 also involve larger scale structures which fill the entire ball. 
Examination of the axisymmetric contribution shown in panel (\textit{d}) reveals a mostly equatorially anti-symmetric structure with five radial nodes.

\begin{figure*}
    \centering
	\includegraphics[width=0.99\linewidth]{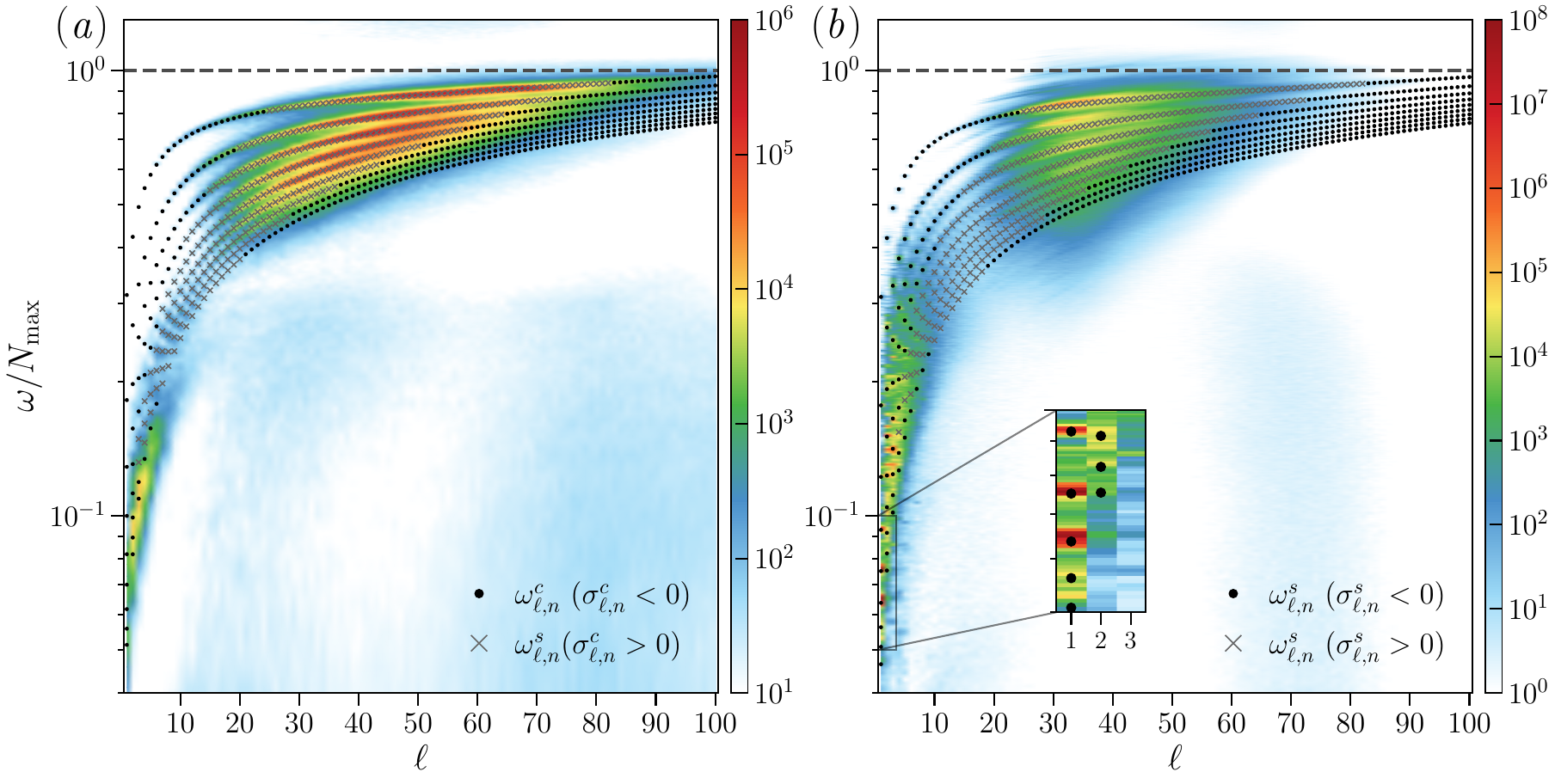}
    \caption{One-sided power spectral density $\mathcal{E}_P^\ell$ close to the outer boundary  ($r = 0.97$, see \ref{eq:fourier_pol_energy}) in the $(\ell, \omega)$-plane, computed
    for $t \in [0.01, 0.028]$ (panel \textit{a}) and at the statistically-steady state (panel \textit{b})  for the model with $\RaT = 10^9$ and $\Rinv = 2.75$ (see Fig.~\ref{fig:igm_configs}). The markers
    correspond to the eigenfrequencies $\omega_{\ell,n}$ of the internal gravity modes computed with \texttt{LSB} for the
    radial orders $n \in [1, 9]$, respectively computed against the conductive and time-averaged spherically-symmetric profiles in panels (\textit{a}) and (\textit{b}). Grey crosses (black dots) correspond to linearly unstable (stable) IGMs with $\sigma_{\ell, n} > 0$ ($\sigma_{\ell, n} < 0$).  
    The horizontal dashed lines mark the location of the maximum Brunt-Väisälä frequency $\Nmax$. The inset in the right panel highlights the power spectral density in the low degree  and low frequency modes with $\ell \leq 3$ and $\omega \leq 0.1 \Nmax$.}
    \label{fig:time_rad_fft}
\end{figure*}

\begin{figure*}
    \centering
    \includegraphics[width=\linewidth]{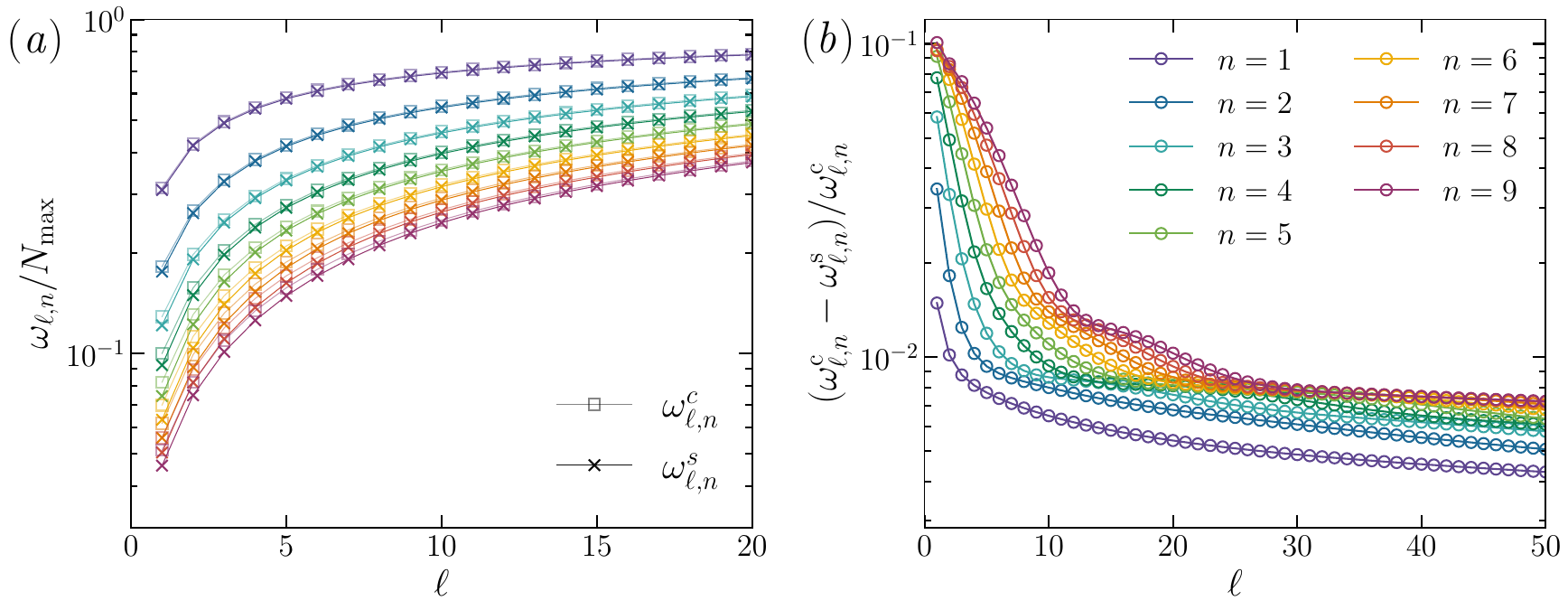}
    \caption{(\textit{a}) Eigenfrequencies of the internal gravity modes computed against the conducting state (open squares, $\omega_{\ell,n}^c$) and against the time-averaged spherically-symmetric saturated state (crosses, $\omega_{\ell,n}^s$) as a function of the spherical harmonic degree  for the configuration with $\RaT=10^9$ and $\Rinv=2.75$ considered in the PSD analysis shown in Fig.~\ref{fig:time_rad_fft}. (\textit{b}) Relative frequency difference between both sets of eigenfrequencies as a function of the spherical harmonic degree. In both panels, each colored solid lines corresponds to one given radial order $n$.}
    \label{fig:comp_cond_sat}
\end{figure*}

In order to carry out a more quantitative analysis, 
we follow \citet{alvan_theoretical_2014} and \citet{bouffard_convective_2020} and consider the spectral distribution of the poloidal kinetic energy density at a given radius $\mathcal{E}_P^\ell(r,t)$ defined in Eq.~\eqref{eq:pol_energy_density}.
We 
compute a discrete Fourier transform of $\pol_\lm$ and $\partial (r\pol_\lm) / \partial r$ windowed by a Hann function.
 The corresponding one-sided power spectral density (PSD) at radius $r$ and degree $\ell$ reads
\begin{equation}\label{eq:fourier_pol_energy}
    \mathcal{E}^\ell_P(r, \omega) \equiv  \frac{\ell(\ell+1)}{2 r^2} \sum_{m=-\ell}^\ell
     \left[%
    \ell(\ell+1) \left| \widetilde{\pol}_\lm(r, \omega) \right|^2 
    + \left| \frac{\partial (\widetilde{r \pol}_\lm)}{\partial r}(r, \omega) \right|^2
    \right],
\end{equation}
where the tilde denotes the Fourier transforms of the fields.
Figure~\ref{fig:time_rad_fft} shows the one-sided PSD \eqref{eq:fourier_pol_energy} in the $(\ell, \omega)$-plane, 
at $r = 0.97$ (in the vicinity of the outer boundary) where the 
modes of larger growth rates develop. The left panel corresponds to early stages of the 
simulation with the PSD
computed around time $t_1$, while the right panel illustrates the statistically-steady state. 
In both panels, we see localized peaks of energy forming ridges against a weakly energetic background. In
Fig.~\ref{fig:time_rad_fft}(\textit{a}), grey crosses and black dots mark the location of the respectively linearly unstable
and stable gravity modes computed with \texttt{LSB} against the conductive state. For the sake
of clarity, only the radial orders $n$ featuring at least one unstable IGM are represented, here for
$1 \leqslant n \leqslant 9$. An excellent match between the energetic ridges and the linear modes is observed.
Each localized peak of the PSD can be attributed to one single IGM of radial order $n$, spherical
harmonic degree $\ell$ and eigenvalue $\sigma_{\ell,n}^c+\iu \omega_{\ell,n}^c$, where the $c$ superscript has been introduced to stress that the linear stability analysis have been conducted against the \emph{conductive state}. In the $(\ell, \omega)$-plane, one individual energetic ridge is formed by gravity modes that share the same radial order $n$ and whose angular frequency increases
with $\ell$. At a given $\ell$, the dispersion relation \eqref{eq:omega} established in the diffusivity-free limit dictates that the
angular frequency decreases with increasing radial order. The upper ridge then corresponds to the fundamental gravity mode. The spacing between two adjacent ridges decreases with 
the spherical harmonic degree, confining the modes to a narrower frequency domain close to the maximum Brunt-Väisälä
frequency $\Nmax$ (dashed line in Fig.~\ref{fig:time_rad_fft}). Lower frequency modes become linearly stable upon
increasing $\ell$ due to the increasing role played by viscosity. Finally, the dominant energetic content
is reached for $30 \lesssim \ell \lesssim 70$, where we find the largest growth rates.

Looking now at Fig.~\ref{fig:time_rad_fft}(\textit{b}), the energy distribution in the saturated state of the simulation
features several notable differences with the early stages (Fig.~\ref{fig:time_rad_fft}\textit{a}). For frequencies exceeding $\omega \approx
0.3\Nmax$, high energetic content is now restricted to a narrower range of degrees, roughly spanning
$25 \lesssim \ell \lesssim 45$. Furthermore, the PSD is now dominated by several discrete patches corresponding to
$\ell = 1$ which are in agreement with the structure observed in Fig.~\ref{fig:igm_configs}(\textit{d}). However, these peaks do
not match the eigenfrequencies 
$\omega_{\ell,n}^c$
computed against the conductive background. For
instance, the peak of energy corresponding to $\ell = 1$ and $\omega/\Nmax \approx 0.075$ observed in Fig.~\ref{fig:time_rad_fft}(\textit{b})
cannot be associated with any eigenfrequency $\omega_{\ell,n}^c$. This difference is due to the changes in the mean temperature and composition profiles once the instability has saturated. The mean values of
the Nusselt and Sherwood numbers are about $\overline{Nu} \approx \overline{Sh} \approx 1.05$. Recalling the definition of these numbers given in Eq.~\eqref{eq:nuss_sherwood}, those values imply that the temperature and composition contrasts across the sphere has dropped from $0.5$ in the conducting state to $0.47$ at saturation. Nonetheless, these small changes are sufficient
to yield a sizeable shift in the eigenfrequencies of the low degree modes.

As a matter of fact, low degree IGMs are expected to exhibit the strongest sensitivity to changes of the background profiles since their eigenfunctions span the entire fluid volume. To illustrate this effect, Fig.~\ref{fig:comp_cond_sat} shows a comparison between the normalized eigenfrequencies computed against the conducting state $\omega_{\ell, n}^c$ with those computed against the time-averaged spherically symmetric state ($\tmean$,$\ximean$) of the saturated DNS, $\omega_{\ell, n}^s$,  here denoted with a superscript $s$. As shown in panel (\textit{a}), the eigenfrequencies of the IGMs in the saturated state are systematically lower than their counterparts in the conductive state, i.e. $\omega_{\ell, n}^s < \omega_{\ell, n}^c$. To quantify this difference, panel (\textit{b}) shows the relative frequency shift between both sets of eigenfrequencies. Consistent with the radial structure of the eigenfunctions, this difference decreases with the degree $\ell$ and increases with the radial order $n$, reaching about $10\%$ for $\ell=1$ and $n > 5$. For $\ell \gtrsim 20$, the relative frequency difference becomes marginal, falling below $1\%$.

\begin{figure*}
    \centering
    \includegraphics[width=\linewidth]{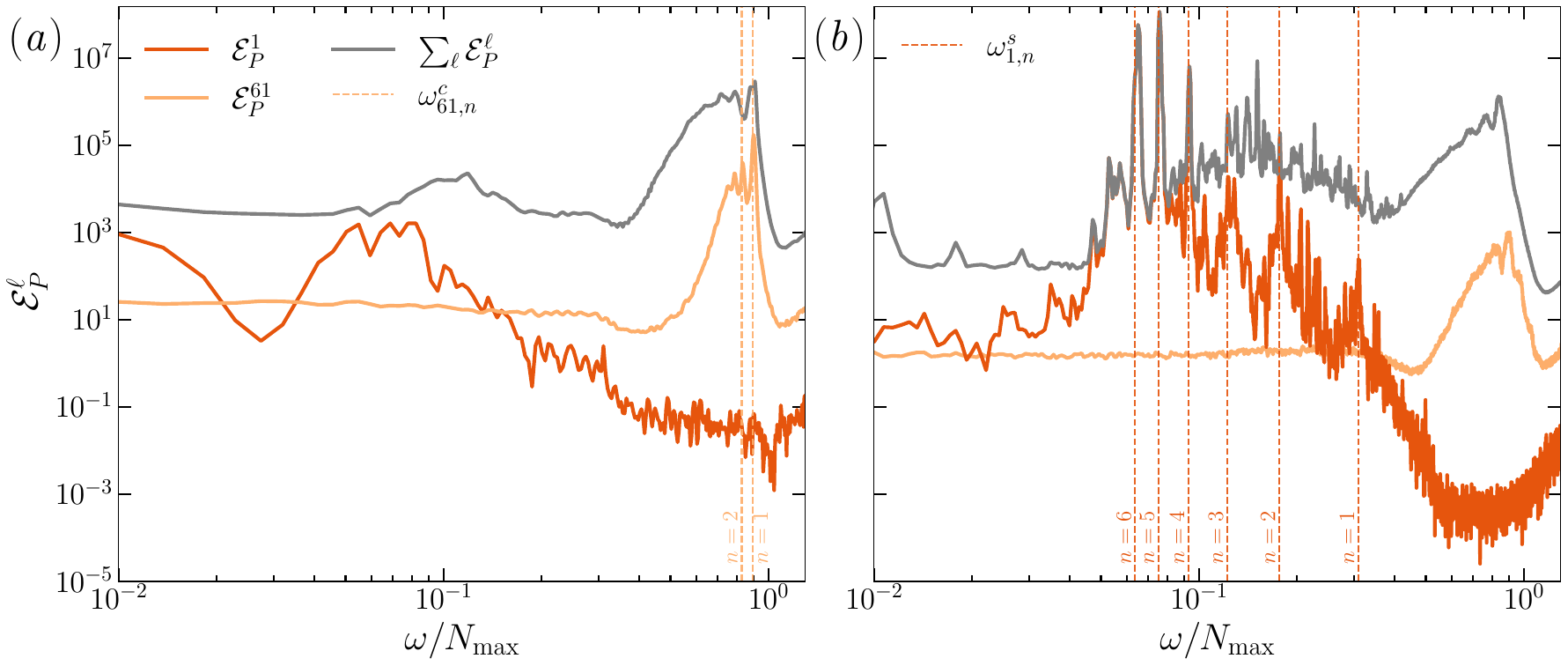}
    \caption{One-sided power spectral density $\mathcal{E}_P^\ell$ at $r=0.97$ for $\ell=1$ and $\ell=\ell_\text{FG}=61$ as well as the total poloidal energy $\sum_\ell \mathcal{E}_P^\ell$ as a function of the normalized frequency $\omega/\Nmax$ for the model with $\RaT = 10^9$ and $\Rinv = 2.75$. Panels (\textit{a}) and (\textit{b}) correspond to the same timespans considered in Fig.~\ref{fig:time_rad_fft}. In both panels, the dashed vertical lines mark the location of selected eigenfrequencies.}
    \label{fig:polenergy}
\end{figure*}

Coming back to the analysis of the PSD, the grey crosses and black dots displayed in Fig.~\ref{fig:time_rad_fft}(\textit{b}) now correspond to the eigenvalues $\sigma_{\ell, n}^s+\iu \omega_{\ell,n}^s$. Conducting the linear stability analysis against the saturated state enables us to attribute the three peaks of energy at degree $\ell = 1$ --see the zoomed-in inset for details-- to three internal gravity modes of radial orders $n = 4, 5, 6$, all of them being linearly stable, i.e. with $\sigma^s_{\ell,n} < 0$.
To further illustrate the changes in the energy distribution, Fig.~\ref{fig:polenergy} shows the one-sided PSD at $r=0.97$ as a function of $\omega/\Nmax$ for the selected degrees $\ell = [1,\ell_\text{FG}]$ alongside the total poloidal kinetic energy for the two timespans considered in Fig.~\ref{fig:time_rad_fft}. The poloidal energy in the early stage of the simulations (panel \textit{a}) is mostly carried by frequencies exceeding $\omega  \approx 0.5\Nmax$, with a distinct peak matching the frequency of the FG mode $\ell_\text{FG}=61$, $n_\text{FG}=1$ (rightmost dashed vertical line). At the saturated state (panel \textit{b}), the energy spectrum features distinguished peaks corresponding to $\ell=1$ IGMs with $n\in[4,5,6]$,  which now exceeds the energetic content of the smaller-scale modes --with say $\omega > 0.5 \Nmax$-- by two orders of magnitude. Figure~\ref{fig:polenergy} confirms, from a different angle, the trends already observed in Fig.~\ref{fig:time_rad_fft}.

\subsection{Triadic resonance}
\label{sec:triad}

In order to explain the dominant energy content of the linearly stable modes with $\ell = 1$,
we explore the possibility of three-wave resonant weakly nonlinear interaction of IGMs.
Considering two interacting linearly unstable modes respectively characterized by $(\omega^{(1)}, n^{(1)}, \ell^{(1)}, m^{(1)})$ and $(\omega^{(2)}, n^{(2)}, \ell^{(2)}, m^{(2)})$, the resonance condition with a third linearly stable IGM $(\omega^{(3)}, n^{(3)}, \ell^{(3)}, m^{(3)})$
is expressed by
\begin{equation}\label{eq:omegas}
    \vert \omega^{(1)} \pm \omega^{(2)} \vert = \omega^{(3)} \:.
\end{equation}

\begin{figure*}
    \centering
    \includegraphics[width=0.6\linewidth]{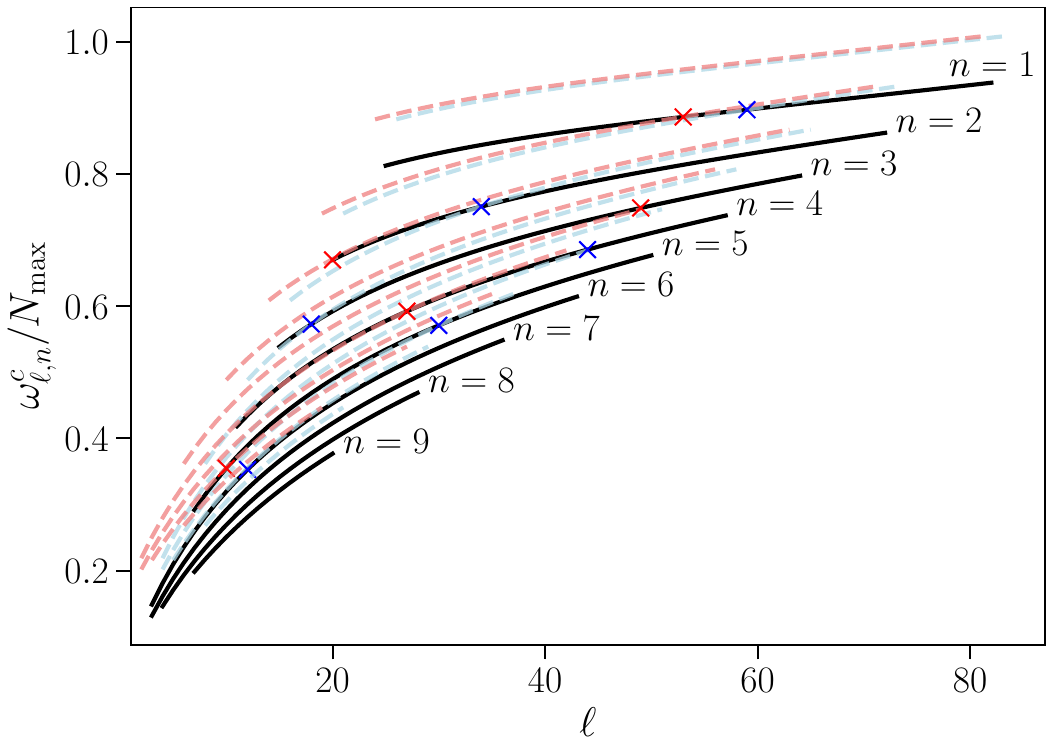}
    \caption{Graphical representation of the conditions for three-wave resonant interaction following \citet[][his Fig.~2]{Ball_1964}. Solid black lines show the dispersion relation $\omega^c_{\ell,n}/\Nmax$ as a function of $\ell$ for $n\in[1,9]$ for all the linearly unstable modes --with $\sigma^c_{\ell, n} > 0$-- obtained when solving the generalized eigenvalue problem \eqref{eq:generalised_eigv_prob} for $\RaT=10^9,\ \Rinv=2.75$. Choosing the target mode to be $\ell^{(3)}=1$ and $\omega^{(3)}=\omega^c_{1,6} \approx 0.07\Nmax$, the blue (red) dashed curves show the same dispersion relation offset horizontally by $1$ ($-1$) and vertically by $\omega^{(3)}=\omega^c_{1,6}$. The blue (red) crosses highlight the intersections between black and blue (red) lines where the resonance conditions are met.
    }
    \label{fig:triadic}
    \centering
    \includegraphics[width=\linewidth]{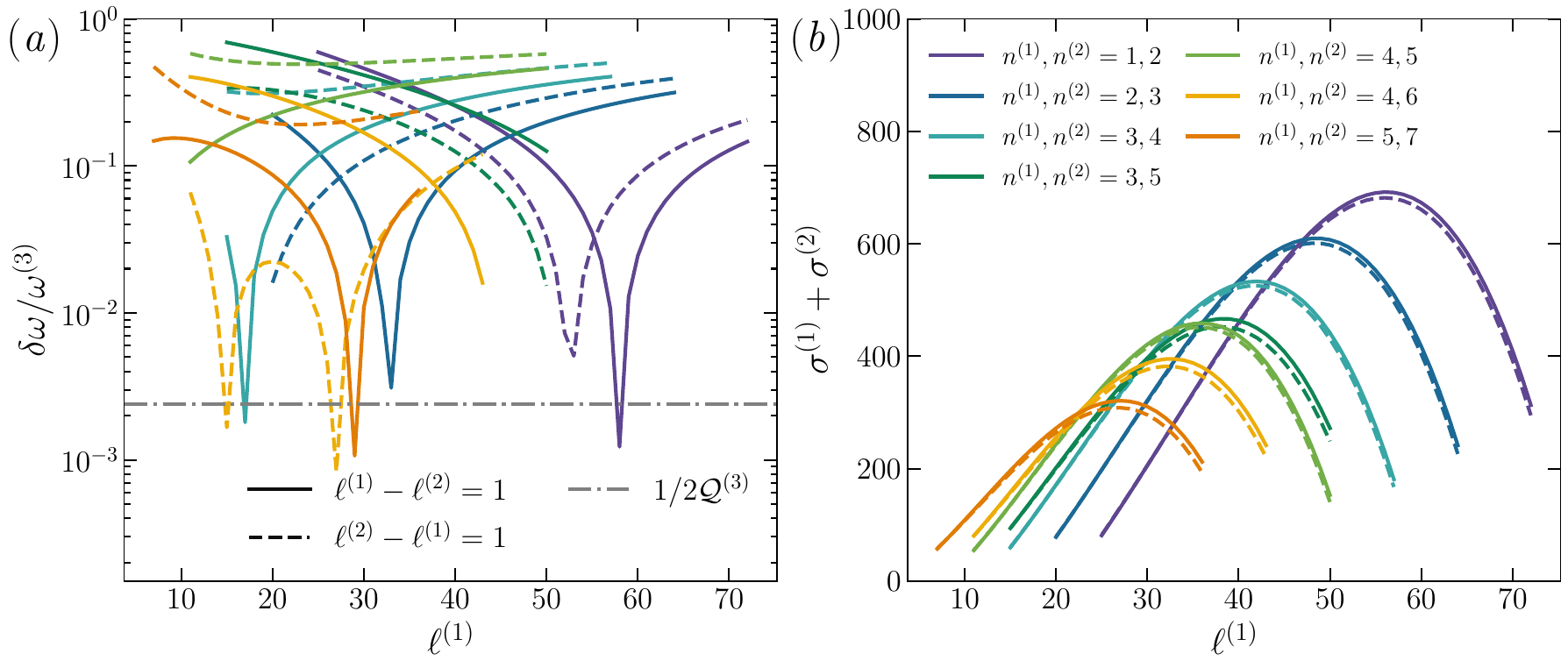}
    \caption{(\textit{a}) Relative frequency mismatch $\delta\omega/\omega^{(3)}$ \eqref{eq:del_omg} as a function of the degree $\ell^{(1)}$ (see text for details) for the possible combinations of ridges found in Fig.~\ref{fig:triadic} for the same targeted eigenfrequency $\omega^{(3)}=\omega^c_{1,6}$. (\textit{b}) Corresponding sums of the growth rates of the two linearly-unstable internal gravity modes  $\sigma^{(1)}+\sigma^{(2)}$. In both panels, the colored lines correspond to the different possible combinations of radial ridges involved in the triadic resonance from Fig.~\ref{fig:triadic}.}
    \label{fig:res_cond}
\end{figure*}

In addition, triadic interactions of waves in spherical geometry are governed by
coupling integrals over the angular directions, which involve triple products of spherical harmonics, the so-called Adams-Gaunt and Elsasser integrals \citep[e.g.][]{Bullard54}. In absence of rotation,
internal gravity modes take the form of a purely poloidal flow (see Appendix~\ref{appendix:lin_eq}). As demonstrated by \citet[][their \S~5]{ivers-sph-2008}, the coupling integrals then solely involve Adams-Gaunt integrals. The conditions for resonant interactions between three IGMs in spherical geometry hence read \citep{james-adams-integral-1973}:
\begin{align}
    & m^{(1)} + m^{(2)} + m^{(3)} = 0 \;, \label{eq:res_ms} \\
    & \ell^{(1)} + \ell^{(2)} + \ell^{(3)} \quad \text{is even,} \label{eq:res_ells} \\
    & | \ell^{(1)} - \ell^{(2)} | \leqslant \ell^{(3)} \leqslant \ell^{(1)} + \ell^{(2)} \;. \label{eq:res_ells2}
\end{align}

The PSD at $r=0.97$ shown in Fig.~\ref{fig:polenergy}(\textit{b}) is dominated by three 
localized peaks at normalized frequencies
$\omega / \Nmax \approx [ 0.065, 0.075, 0.092]$. They respectively correspond to the 
eigenfrequencies $\omega_{\ell, n}^s$ of $\ell=1$ IGMs with radial order $n=6$, $n=5$ and 
$n=4$. Owing to the changes of the background state, these three modes initially possessed 
slightly higher eigenfrequencies $\omega_{\ell,n}^c/\Nmax \approx[0.070, 0.082, 0.100]$ when 
the background was close to the conductive state.
Because the dispersion relation of gravity modes is degenerate in $m$, the resonance 
condition on the azimuthal wavenumber \eqref{eq:res_ms} is unconditionally satisfied.
Choosing the $\ell=1$, $n=6$ IGM as the target mode, we hence look for pairs of unstable 
IGMs with degrees $\ell^{(1)}$ and $\ell^{(2)}$ such that $| \ell^{(1)} - \ell^{(2)} | = 1$, 
and $|\omega^{(1)}-\omega^{(2)}|=\omega^{(3)}=\omega^c_{1,6}\approx0.070\Nmax$.
To evaluate when those resonance conditions are met, we adopt in Fig.~\ref{fig:triadic} a 
graphical procedure introduced by \citet[][see his Fig.~2]{Ball_1964}.
The solid black lines represent the normalized eigenfrequencies $\omega_{\ell, n}^c / \Nmax$ 
as a function of $\ell$ for all the linearly unstable modes computed with \texttt{LSB} about 
the conductive state. As in Fig.~\ref{fig:comp_cond_sat}(\textit{a}), each individual line 
corresponds to one given radial order $n$.

Following \citet{Ball_1964}, all the branches of the dispersion relation are then replicated 
with their origin translated to $(\pm 1,\omega^c_{1,6}/\Nmax)$ (colored dashed line).
By construction, the intersections between the original and translated dispersion curves 
identify the IGMs which fulfill the resonance conditions 
(\ref{eq:omegas}-\ref{eq:res_ells2}). This procedure leaves us with $11$
combinations, highlighted by the colored crosses in Fig.~\ref{fig:triadic}. 

To narrow down the number of candidates, we examine the quality of the resonance in terms of the frequency detuning $\delta \omega$ here defined by the mismatch between the forcing frequency $|\omega^{(1)}-\omega^{(2)}|$ and the target mode frequency $\omega^{(3)}$:
\begin{equation}\label{eq:del_omg}
\delta \omega = \left||\omega^{(1)}-\omega^{(2})|-\omega^{(3)}\right|\,.
\end{equation}
For the resonance to be effective, this detuning must remain smaller than the typical width of the resonance peak. The driving frequency must hence fall within a frequency bandwidth related to the quality factor of the resonant mode $\qual^{(3)}$, implying that
\begin{equation}
    \dfrac{\delta \omega}{\omega^{(3)}} \leq \dfrac{1}{2\qual^{(3)}},
\end{equation}
where $\qual^{(3)}$ is defined by
 \begin{equation}\label{eq:smooth_res}
\qual^{(3)}\equiv\dfrac{\omega^{(3)}}{2|\sigma^{(3)}|}\,.
 \end{equation}
Figure~\ref{fig:res_cond}(\textit{a}) shows the relative frequency mismatch $\delta\omega/\omega^{(3)}$ as a function of the degree $\ell^{(1)}$ for all the possible combinations of ridges evidenced in Fig.~\ref{fig:triadic}. The horizontal line corresponds to the critical value $1/2\qual^{(3)}$. The efficiency of the nonlinear coupling is maximized for combinations of IGMs located below this threshold, since they satisfy the condition \eqref{eq:smooth_res}.
Only five
triads meet this condition, among which the $(\ell^{(1)}=59,n^{(1)}=1)$ and $(\ell^{(2)}=58,n^{(2)}=2)$ pair of IGMs features the largest combined growth rates $\sigma^{(1)}+\sigma^{(2)}$ due to their proximity 
with the FG mode with 
$\left(\ell_\text{FG} = 61,n_\text{FG}=1\right)$, as illustrated in 
Fig.~\ref{fig:res_cond}(\textit{b}) (solid blue line).
This makes these modes the strongest contributors to the transfer of energy to the $(\ell^{(3)}=1, n^{(3)}=6)$ linearly stable IGM.

To confirm this specific mode combination, we need to separate the contributions from 
the different internal gravity modes. While this could in principle be achieved by projecting 
onto the neutral diffusivity-free IGMs --which form an orthogonal subset for each degree $\ell$-- 
the discrepancy with the full generalized eigenvalue problem \eqref{eq:generalised_eigv_prob} 
reaches its maximum precisely for the $\ell=1$ modes we are focusing on (see 
Fig.~\ref{fig:comp_cond_bess} in Appendix~\ref{appendix:inviscid_modes}). 
 In addition, since the matrix $\mathsfbi{A}_\ell$ entering
Eq.~\eqref{eq:generalised_eigv_prob} is not Hermitian, its eigenvectors are not mutually orthogonal.
Rather than using the conjugate transposes of the matrices 
$\mathsfbi{A}_\ell$ and $\mathsfbi{B}_\ell$, we set out to derive the adjoint of
the continuous problem and discretize it in the same way as the forward problem.
To that end, 
as detailed in Appendix~\ref{sec:appendix_adjoint}, we use 
the inner product 
\begin{equation}
\langle \vec{X}, \vec{Y} \rangle = \int_0^1 \vec{X}^\dagger \vec{Y} r^2 \dd r
\end{equation}
between three-component functions of $r$, where $\dagger$ denotes the Hermitian conjugate. 
For each degree $\ell$, the adjoint eigenvectors $\mathbf{\Phi}_\ell$ are the 
 solutions of 
 \begin{equation}\label{eq:adjoint_gevp}
\mathsfbi{A}^\dagger_\ell \mathbf{\Phi}_{\ell}=\lambda^*_{\ell} \mathsfbi{B}^\dagger_\ell \mathbf{\Phi}_{\ell},
\end{equation}
where  $\mathsfbi{A}^\dagger_\ell$ and $\mathsfbi{B}^\dagger_\ell$ are
the discretized adjoint operators, and $\lambda_{\ell}^*$ are the complex conjugates of the eigenvalues of
Eq.~\eqref{eq:generalised_eigv_prob}. Additional details on the construction of the discrete operators $\mathsfbi{A}^\dagger_\ell$ and
$\mathsfbi{B}^\dagger_\ell$ are provided in Appendix~\ref{sec:appendix_adjoint}. 
Equation~\eqref{eq:adjoint_gevp} is again solved with \texttt{LSB}. 
Following the notations adopted earlier, 
 the adjoint eigenvectors are indexed with a second subscript $n$
which characterizes their radial order, with
$\mathbf{\Phi}_{\ell,n} = \left[\widehat{\pol}^\text{adj}_{\ell,n}, \widehat{\vartheta}^\text{adj}_{\ell,n}, \widehat{\xi}^\text{adj}_{\ell,n}\right]^T$.
For each $(\ell, n)$ pair, the adjoint eigenvectors are then normalized to fulfill the following  bi-orthogonality relation
\begin{equation}
\langle \mathbf{\Phi}_{\ell, n}, \mathsfbi{B}_\ell \mathbf{\Psi}_{\ell,p} \rangle =
\langle \mathsfbi{B}_{\ell}^\dagger \mathbf{\Phi}_{\ell, n}, \mathbf{\Psi}_{\ell,p} \rangle = \delta_{np}\,.
\end{equation}

With both sets of eigenvectors $\mathbf{\Psi}_{\ell,n}$ and $\mathbf{\Phi}_{\ell, n}$ in hand,
we assemble, for each timestep of a given nonlinear simulation,
the following  state vector 
\begin{equation}
    \mathbf{\Psi}^\text{DNS}_{\ell m} = [\pol_{\ell  m},\vartheta_{\ell m},\xi_{\ell m}]^T(r,t),
\end{equation} 
for each spherical harmonic degree and order. This vector is then decomposed onto the \emph{regular} eigenvectors obtained from Eq.~\eqref{eq:generalised_eigv_prob} such that
\begin{equation}
    \mathbf{\Psi}^\text{DNS}_{\ell m}(r,t) = \primedsum_{n=-\infty}^\infty c_{\ell m,n}(t) \mathbf{\Psi}_{\ell,n}(r),
    \label{eq:exp_n}
\end{equation}
where the prime on the summation indicates that the $n=0$ coefficient has been omitted.
In the above equation, $c_{\ell m,n}(t)$ are the complex-valued amplitude coefficients computed by projecting 
the DNS state vector onto the \emph{adjoint} eigenvectors according to
\begin{equation}
\disp c_{\ell m,n}(t)=\langle \mathsfbi{B}_\ell \mathbf{\Phi}_{\ell n},\mathbf{\Psi}^\text{DNS}_{\ell m} \rangle\,.
\end{equation}
In the above equation the terms involving negative radial indices are evaluated using the 
symmetry relations $\mathbf{\Psi}_{\ell,-n}=\mathbf{\Psi}_{\ell,n}^*$, 
$\mathbf{\Phi}_{\ell,-n}=\mathbf{\Phi}_{\ell,n}^*$. 
The total poloidal kinetic energy density for a given degree $\ell$ can be further partitioned as
\begin{equation}
E_P^\ell(t)= \primedsum_{n=-\infty}^{\infty} \primedsum_{p=-\infty}^{\infty}  E_P^{\ell, n,p}(t),
\end{equation}
where $E_P^{\ell, n,p}$ is expressed by
\begin{equation}
    E_P^{\ell, n,p}(t)=\sum_{m=-\ell}^{\ell} c_{\ell m, n}(t) c^*_{\ell m, p}(t)  \widehat{E}_P^{\ell, n, p}\,.
    \label{eq:nrj_adj}
\end{equation}
Here, the spatial weighting factor $\widehat{E}_P^{\ell, n,p}$ only depends on the radial profiles of the poloidal eigenfunctions with
\begin{equation}
\displaystyle \widehat{E}_P^{\ell, n,p}=
  \dfrac{\ell(\ell+1)}{2 \mathcal{V}} \int_0^{1} \left[\ell(\ell+1) \widehat{\pol}_{\ell,n} \widehat{\pol}_{\ell,p}^* +\dfrac{\dd (r \widehat{\pol}_{\ell n})}{\dd r}
  \dfrac{\dd (r \widehat{\pol}^*_{\ell p})}{\dd r}
  \right]\dd r\,.
\end{equation}
Structurally, $\widehat{E}_P^{\ell, n,p}$ form the coefficients of a Hermitian matrix which maps how the poloidal energy at a degree $\ell$ is projected onto the IGMs with the same degree.
The diagonal terms capture the positive-definite self-contributions of a given IGM of radial order $n$, while off-diagonal entries represent cross-contributions --or interferences between modes-- which can either act constructively or destructively.

To simplify the above expression, we rely in the following on two assumptions: (\textit{i}) 
the expansion series is truncated to only retain the $n_m\approx 10$ first internal gravity modes of a given degree $\ell$; (\textit{ii}) cross-contributions are neglected by keeping only the diagonal terms $E_{P}^{\ell ,n,n}$ in Eq.~\eqref{eq:nrj_adj}. This latter hypothesis is justified when the operator $\mathsfbi{A}_\ell$ is not too far from being self-adjoint, a reasonable assumption consistent with our prior discussion. Consequently, we approximate the energy density by
\begin{equation}\label{eq:nrj_mode_approx}
E_P^\ell(t) \approx \sum_{n=1}^{n_m} E_P^{\ell, n}(t)
\end{equation}
where
\begin{equation}
E_P^{\ell, n}(t) \equiv E_P^{\ell, n, n}(t)+E_P^{\ell, n, -n}(t)  =\sum_{m=-\ell}^{m=\ell}
\left| c_{\ell m, n}(t)\right|^2 \widehat{E}_P^{\ell, n,n}
+\left| c_{\ell m, -n}(t)\right|^2 \widehat{E}_P^{\ell, n,-n}\,.
\end{equation}


\begin{figure*}
    \centering
    \includegraphics[width=\linewidth]{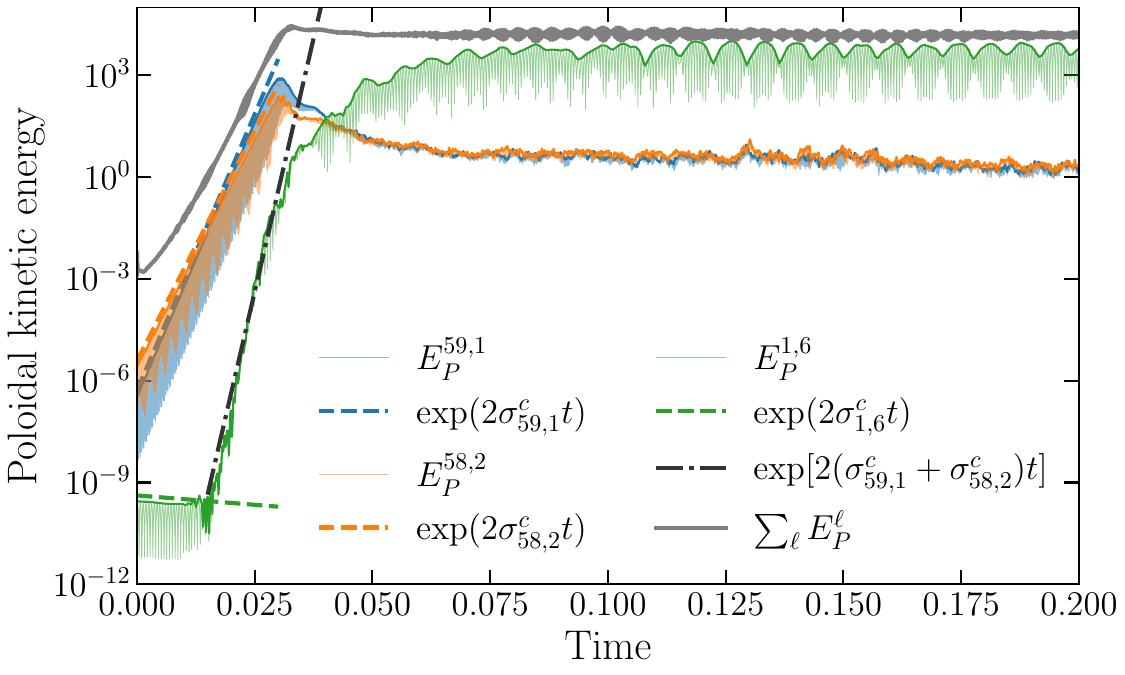}
    \caption{Time evolution of the poloidal energy contained in the internal gravity modes with $(\ell=59,n=1)$, ($\ell=58,n=2)$ and $(\ell=1,n=6)$ computed using Eq.~\eqref{eq:nrj_mode_approx} for the numerical simulation with $\RaT=10^9$ and $\Rinv=2.75$. Dashed lines correspond to the growth rates of these three modes, i.e. $\sigma^c_{59,1}$, $\sigma^c_{58,2}$ and $\sigma^c_{1,6}$,  obtained when solving the generalized eigenvalue problem \eqref{eq:generalised_eigv_prob} against the conducting state. The  dot-dashed black line corresponds to the sum of the growth rates $\sigma^c_{59,1}+\sigma^c_{58,2}$. For each IGM, opaque solid lines tracing the upper envelope of the oscillating signal have been added to ease the comparison with the exponential growthrates.}
    \label{fig:proj_epol_adj}
\end{figure*}


Figure~\ref{fig:proj_epol_adj} shows the time evolution of the poloidal kinetic energy density for the three candidates IGMs previously identified as forming a triad, i.e. $(\ell^{(1)}=59, n^{(1)}=1)$, $(\ell^{(2)}=58, n^{(2)}=2)$ and $(\ell^{(3)}=1, n^{(3)}=6)$. Starting from a random  thermo-chemical noise, the energy density contained in the two unstable IGMs initially grows exponentially following a slope in accordance with their linear growth rates, $2\sigma^c_{59,1}$ and $2\sigma^c_{58,2}$, while the energy contained in the linearly-stable IGM ($\ell^{(3)}=1,n^{(3)}=6$) concomitantly decays up to $t\approx 0.01$ following a slope of $2\sigma^c_{1,6}$ (dashed lines). 
Beyond $t \approx 0.01$, $E_P^{1,6}$ quickly raises with a slope that exactly matches with the sum of the growth rates of the two interacting unstable modes 
$2(\sigma^{c}_{59, 1} + \sigma^{c}_{58, 2})$ (dot-dashed black line).
For $t > 0.04$, the poloidal energy density becomes dominated by the degree $\ell=1$ mode 
and a slow decay of $E_P^{59,1}$ and $E_P^{58,2}$ is observed. 
Once the statistically-steady state has been reached, the temporal evolution of $E_P^{1,6}$ exhibits sizeable modulations on typical timescales which greatly exceed the eigenperiod $2\pi/\omega_{1,6}^c$, most likely attributed to the interactions with the other degree-$1$ IGMs (recall Fig.~\ref{fig:polenergy}). Furthermore, the energy contained in this single internal gravity mode accounts for a large fraction of the total poloidal energy density (solid grey line), occasionally exceeding $50\%$ of the total.
At this stage, however, the modification of the background state by the nonlinear interactions of IGMs is sufficient to yield changes in both the eigenfrequencies and the eigenfunctions of the $\ell=1$ modes (see Fig.~\ref{fig:time_rad_fft}\textit{b}). Once saturation has been reached, it becomes more appropriate to rather conduct the modal projection about the developed mean state $(\tmean,\ximean)$ to ensure an accurate quantification of the energy distribution, an approach that will be addressed in the following section.

To conclude on this analysis of the simulation with $\RaT=10^9$, $\Rinv=2.75$, the modal projection on the adjoint eigenvectors enabled us to attribute the dominance of the large-scale $\ell=1$ mode observed in the snapshot shown in Fig.~\ref{fig:igm_configs}\textit{c} to a triadic interaction of unstable high-degree IGMs.
The same analysis can be carried out, and similar conclusions drawn, for the two other
target modes seen in Fig.~\ref{fig:time_rad_fft}(\textit{b}) such as $\omega^{(3)}_{1,4}$ 
and $\omega^{(3)}_{1,6}$.

\subsection{Parameter dependence}

\begin{figure*}
    \includegraphics[width=\linewidth]{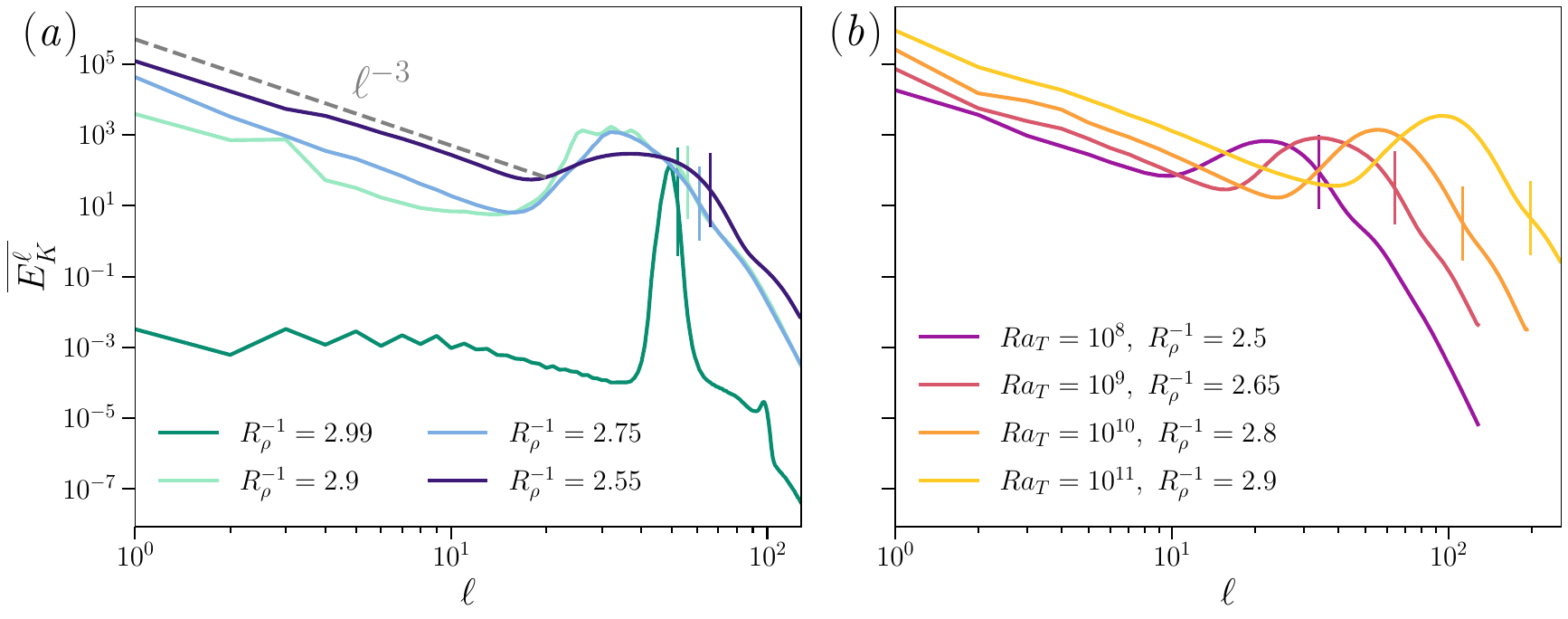}
    \caption{(\textit{a}) Time-averaged kinetic energy density spectra $\overline{E_K^\ell}$ as a function of the spherical harmonic degree $\ell$ for simulations with $\RaT=10^9$ and decreasing inverse  density ratio. (\textit{b}) $\overline{E_K^\ell}$ as a function of $\ell$ for four simulations with increasing thermal Rayleigh numbers. In both panels, the colored vertical segments attach to each individual spectrum correspond to degree of the fastest growing mode $\ell_\text{FG}$.}
    \label{fig:specs}
\end{figure*}
\begin{figure*}
    \includegraphics[width=\linewidth]{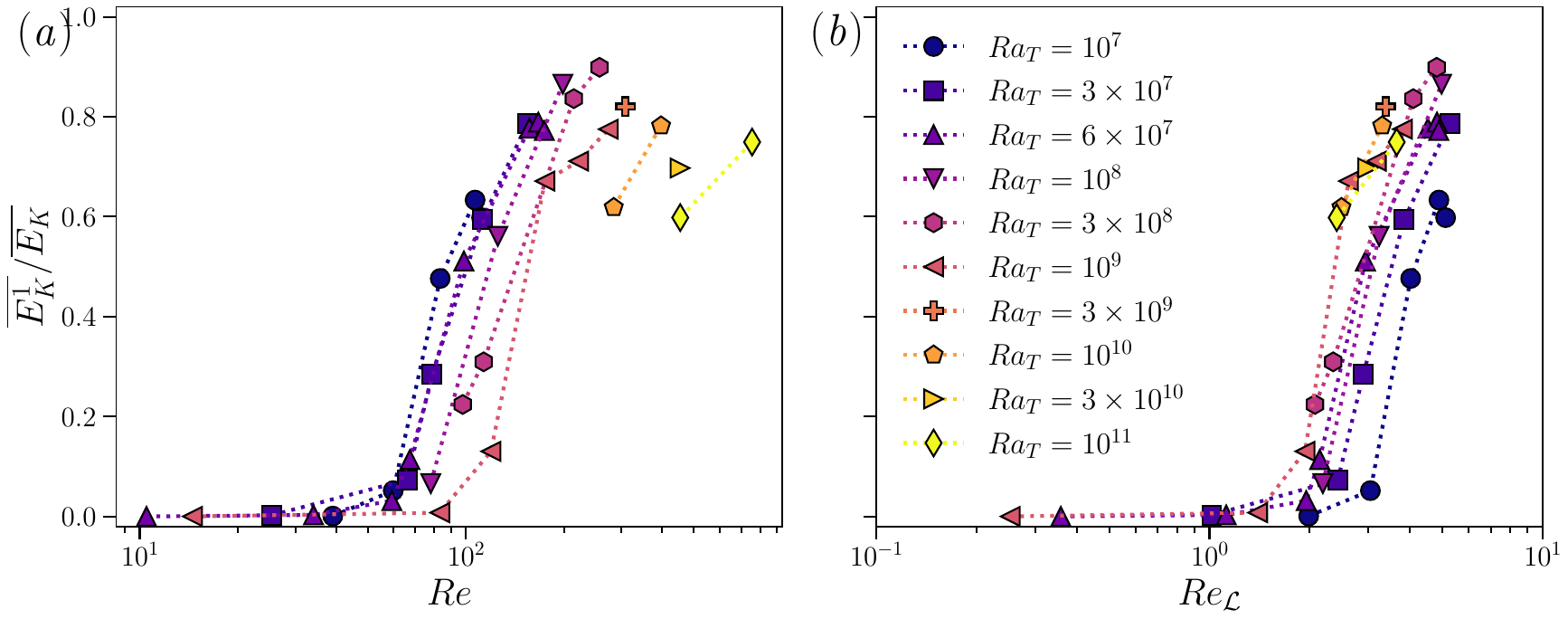}
    \caption{(\textit{a}) Relative fraction of kinetic energy containd in the degree $\ell=1$
    , $\overline{E_K^1}/\overline{E_K}$, as a function of the Reynolds number $Re$. (\textit{b}) Same quantity as a function of the local 
    Reynolds number $\ReL$ based on the length scale of the fastest 
    growing mode defined in Eq.~\eqref{eq:Re_L}.}
    \label{fig:ek_ell1}
\end{figure*}

To examine how these results are affected when the control parameters are changed, we examine in Fig.~\ref{fig:specs} time-averaged energy spectra for decreasing inverse density ratio $\Rinv$ at a fixed thermal Rayleigh number $\RaT=10^9$ (panel \textit{a}) and for increasing $\RaT$ (panel \textit{b}). For this latter comparison, the inverse density ratio also had to be increased concomitantly, owing to the gradual shrinking of the domain of existence of the IGMs when $\RaT$ increases (see below).

For the configuration closest to the onset of oscillatory double diffusive convection --$\RaT=10^9, \Rinv=2.99$ with $\Rinvc=2.992$, panel (\textit{a}), dark green line--, the kinetic energy is confined to a narrow band of degrees centered close to the fastest growing mode $\ell_\text{FG}=52$. For smaller inverse density ratios, 
the spectra appear similar to each other and feature two distinct regions.
Energy peaks at degree $\ell=1$ and decays
approximately as $\ell^{-3}$
up to $\ell\approx 20$, before rising again to form a broad secondary peak about $\ell \approx 40$. 
This aligns with the trends observed in the PSD (see Fig.~\ref{fig:time_rad_fft}\textit{b}). 
The location of the secondary peak at lengthscales larger than $\ell_\text{FG}$, where most of the energy is initially injected, is attributed to the fact that the modes with $\ell \simeq \ell_\text{FG}$ are the primary feeder to the large-scale IGMs via triadic resonance, hence weakening their relative energetic share at saturation. On increasing $\RaT$ (panel \textit{b}), the spectra look structurally the same with the secondary peak being gradually shifted toward larger degrees due to the fact that $\ell_\text{FG} \sim \RaT^{1/4}$.
At this stage, the $-3$ slope is merely an empirical observation 
without formal theoretical grounding. Nonetheless, it is steeper
than the spectrum derived by \citet{GarrettMunk72} \cite[see also][]{garrett_oceanic_1972}
for oceanic gravity waves
or  those obtained in studies of forced internal waves
\citep{LanchonCortet23spec,labarre2025wave}, which rather yield slopes of about $-2$ with respect to the horizontal wavenumber.

Modest variations of the inverse density ratio hence yield significant changes in the energy spectra. For example, decreasing $\Rinv$ from $2.99$ to $2.90$ increases the energy at 
$\ell=1$ by six orders of magnitude, and the narrow band of degrees around $\ell_\text{FG}$ is replaced by a broad spectrum that peaks at $\ell=1$ (Fig.~\ref{fig:specs}\textit{a}). 
To further examine this transition in terms of global 
integrated diagnostics, Fig.~\ref{fig:ek_ell1}(\textit{a}) shows the fraction 
$\overline{E^1_K}/\overline{E_K}$
of energy contained in the
degree-$1$ IGMs 
as a function of the Reynolds number for 
all the nonlinear simulations computed in this study. For each thermal Rayleigh number, the 
ratio increases from negligible values close to onset to more than $50\%$ when the 
inverse density ratio decreases. The transition  happens stiffly and is gradually shifted 
towards larger $Re$ on increasing $\RaT$, meaning that the global Reynolds number defined
in Eq.~\eqref{eq:Re} is not 
the appropriate quantity to describe this transition. Instead, we introduce a local Reynolds number based on the horizontal lengthscale associated with the fastest growing mode 
\citep[see ][\S3.6.3]{Backus1996}
\begin{equation}
    \ReL = Re \mathcal{L},\quad \mathcal{L}=\dfrac{\pi r_\text{mid}}{\ell_\text{FG}},
    \label{eq:Re_L}
\end{equation}
where $r_\text{mid}=0.5$ is the dimensionless mid-depth radius. Figure~\ref{fig:ek_ell1}(\textit{b}) shows the energy ratio $\overline{E^1_K}/\overline{E_K}$ as a function of $\ReL$.
When $\ReL < 1$, the flow remains laminar at the scale of the dominant IGM and the energy content in the degree-$1$ modes remains negligible. Though the overall range of variation is moderate, the transition now occurs when the local Reynolds number $\ReL$ exceeds unity, a threshold which can be interpreted as the onset of turbulence at the scale of the fastest growing mode. Although a weak dependence on $\RaT$ persists, it mostly affects the lower values --say $\RaT \le 3\times 10^8$-- and appears to tapper off for larger Rayleigh numbers.

\begin{figure*}
  \centering
  \includegraphics[width=\linewidth]{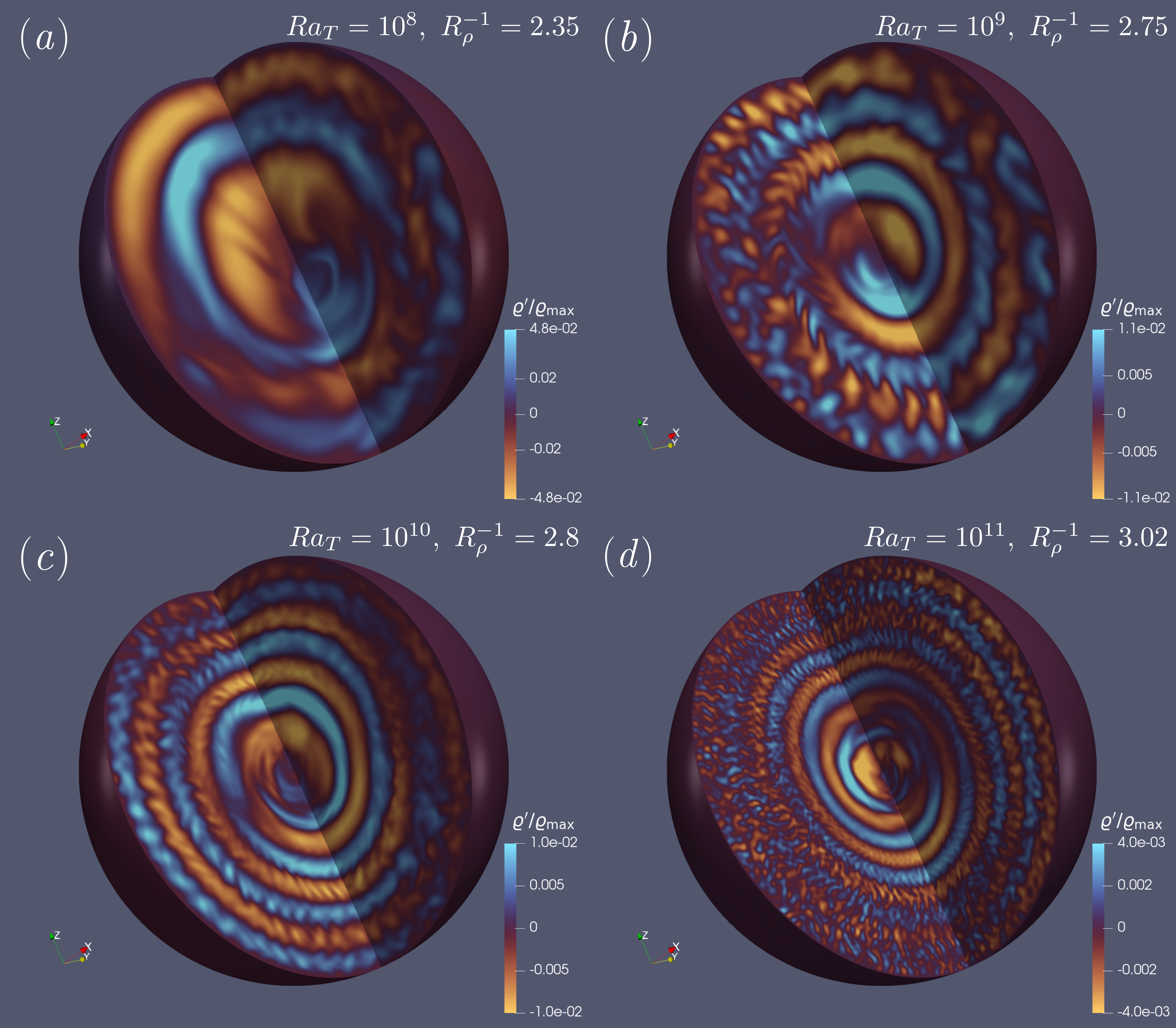}
  \caption{Snapshots of the normalized density fluctuations $\varrho'/\varrho_\text{max}=[\rho(r,\theta,\varphi,t)-\varrho(r)]/\varrho_\text{max}$, with $\varrho$ defined in Eq.~\eqref{eq:density_adim}, for four numerical simulations with increasing thermal Rayleigh numbers.}
  \label{fig:snaps}
\end{figure*}

The oscillatory double-diffusive instability in the unit ball hence saturates in a state dominated by the contributions of internal gravity waves with the largest horizontal scale as soon as the configuration is sufficiently far from onset, i.e. $\ReL > 1$. 
Figure~\ref{fig:snaps} shows snapshots of the normalized density fluctuations for four simulations with $\RaT$ ranging from $10^8$ (panel \textit{a}) to $10^{11}$ (panel \textit{d}) which all feature $\overline{E^1_K}/\overline{E_K} > 0.5$ (see Tab.~\ref{tab:results} for details). The flow is dominated by the spiraling structure of degree-$1$ internal gravity modes, whose radial order gradually increases with the thermal Rayleigh number. 

\begin{figure*}
  \includegraphics[width=0.9\linewidth]{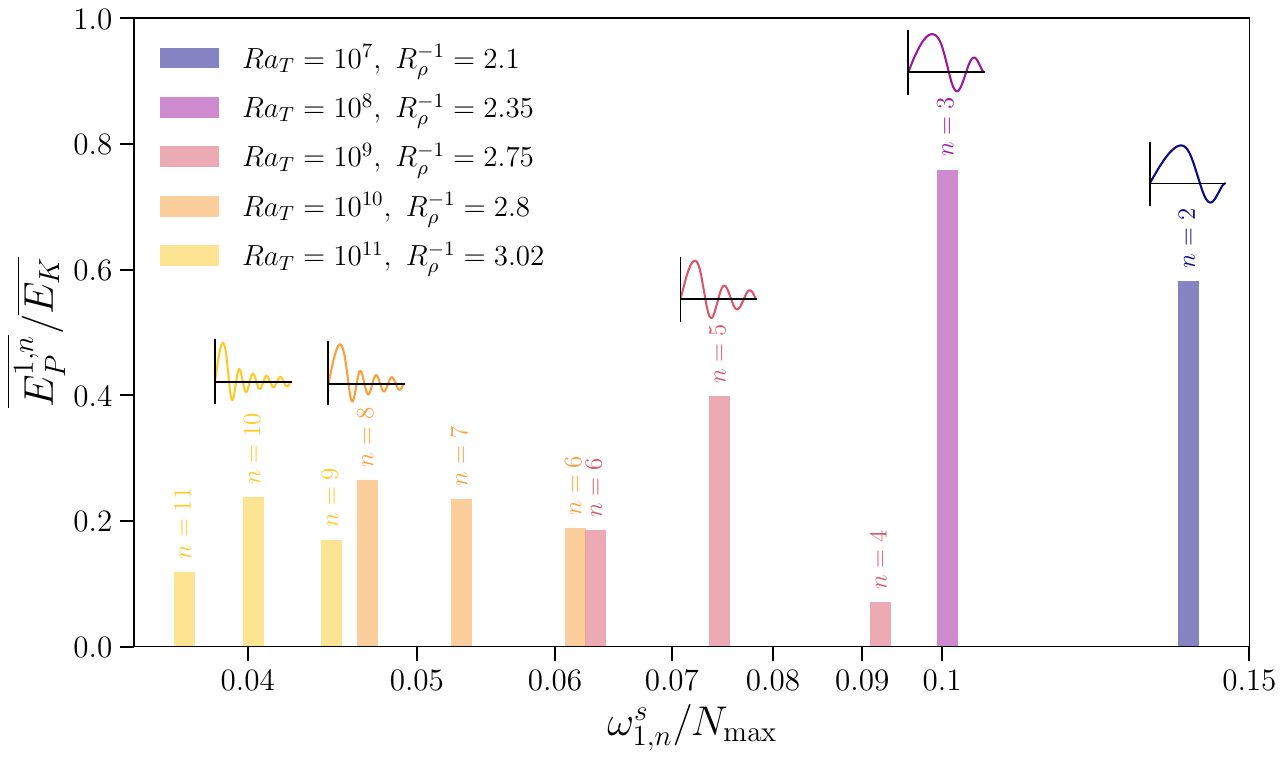}
  \caption{Time-averaged fraction of energy contained in the internal gravity modes 
  of degree $\ell=1$ and radial order $n$,  $\overline{E_P^{1,n}}/\overline{E_K}$ as a function of the normalized eigenfrequencies $\omega_{1,n}^s/\Nmax$ for five numerical simulations with increasing thermal Rayleigh numbers $\RaT$. $\overline{E_P^{1,n}}$ is
  obtained using Eq.~\eqref{eq:nrj_adj} by projecting the DNS fields onto the regular and adjoint eigenfunctions defined about the time-averaged spherically-symmetric saturated state $(\tmean,\ximean)$. For each $\RaT$, the inset above the dominant peak corresponds to the radial profile of the real part of the poloidal potential of the corresponding eigenvector $\mathfrak{Re}\left[\widehat{\pol}_{1,n}(r)\right]$. For the sake of clarity, only the modes which carry more than $5\%$ of the total kinetic energy have been retained for each simulation.}
  \label{fig:nrj_sat}
\end{figure*}

For a more quantitative estimate of this trend, Fig.~\ref{fig:nrj_sat} shows the time-averaged fraction of 
energy contained in the IGMs of degree $\ell=1$ and radial orders $n\in[1,12]$ relative to the total kinetic 
energy density, $\overline{E_P^{1,n}}/\overline{E_K}$, for five numerical simulations spanning $\RaT=10^7$ to 
$10^{11}$. This diagnostic has been constructed by using adjoint and regular eigenvectors 
which allow the DNS fields to be projected and the kinetic energy of a single IGM to be isolated,
according to Eq.~\eqref{eq:nrj_mode_approx}. 
This follows the same approach as in Fig.~\ref{fig:proj_epol_adj} with the notable difference that both sets of eigenvectors are now evaluated about the time-averaged saturated mean state  $(\tmean,\ximean)$ rather than about the motionless conducting state. For each numerical simulation, the inset shows the radial profile of the poloidal eigenfunction corresponding to the energy-dominant IGM.
As the Rayleigh number increases, the mode with the highest energy content is gradually shifted toward lower frequencies and higher radial orders. While a single mode of radial order $n=2$ or $n=3$ contains more than $50\%$ of the total kinetic energy for $\RaT \leq 10^8$, 
the energy tends to be distributed across several IGMs for larger Rayleigh numbers,
with individual contributions accounting for $20-40\%$ of the total.

\begin{figure*}
    \includegraphics[width=\linewidth]{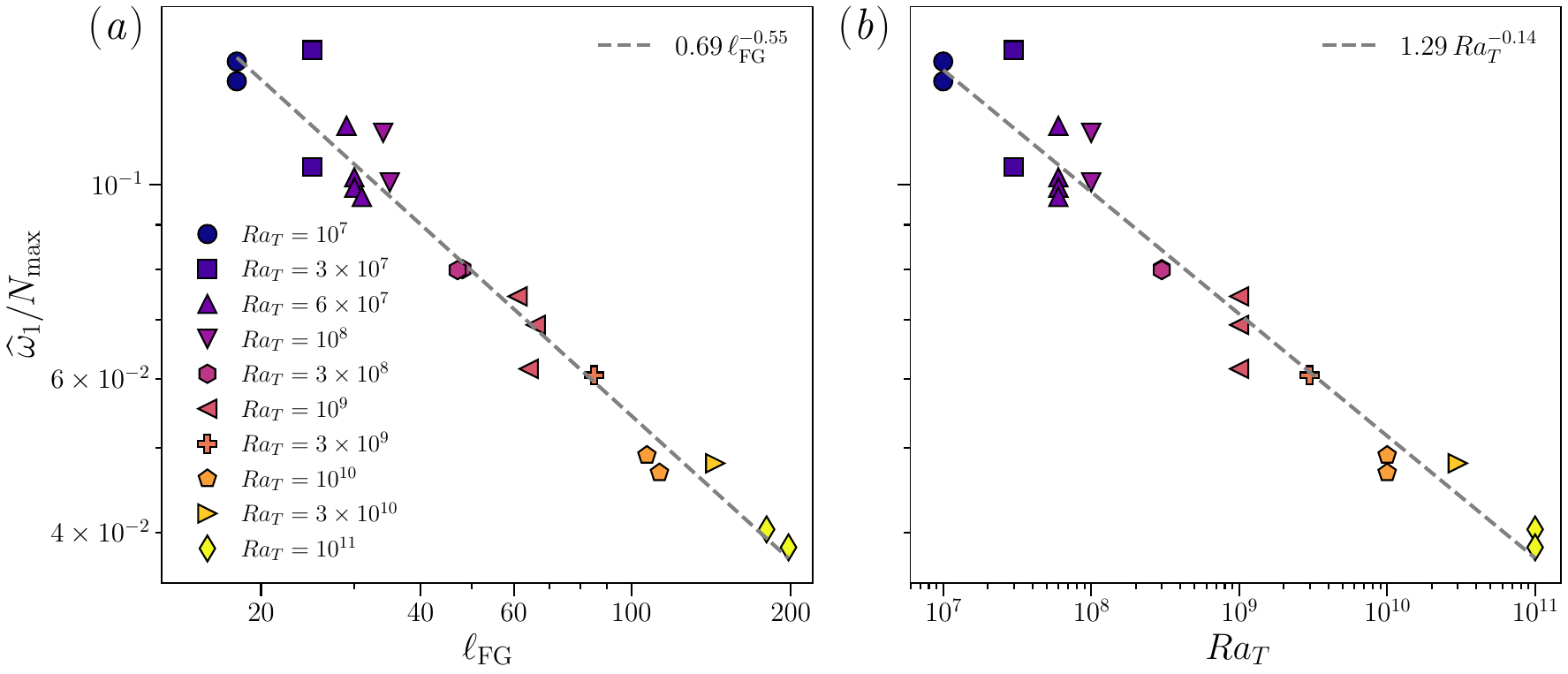}
    \caption{(\textit{a}) Normalized frequency of the degree $\ell=1$ eigenmode $\omgpeak/\Nmax$ which carries the dominant fraction of kinetic energy as a function of the degree of the fastest growing mode $\ell_\text{FG}$. (\textit{b}) Same quantity as a function of the Rayleigh number. In both panels, only the simulations with $\overline {E_K^1}/\overline{E_K} > 0.5$ have been retained. 
    The dashed line correspond to the best-fit to the data.}
    \label{fig:omega_peak}
\end{figure*}

In the following, we introduce $\omgpeak$ as the frequency of the $\ell=1$ eigenmode which carries the largest fraction of kinetic energy, defined by 
\begin{equation}\label{eq:omgpeak}
\omgpeak \equiv \omega^s_{1,\widehat{n}}, \quad \widehat{n} = \argmax_n 
\overline{E_P^{1,n}}\,.
\end{equation}
Gravity waves with a frequency $\omega$ may overturn the stratification when the Froude number 
$Fr= (\tau_\text{nl}\,\omega)^{-1}$ exceeds unity, where $\tau_\text{nl}=Re^{-1}$ is the typical nonlinear timescale. 
Evaluated at the frequency of the dominant mode $\omgpeak$, the Froude numbers of our simulations reach a maximum value of about $Fr\approx0.1$ and decrease with increasing $Ra_T$, placing the solutions safely below the wave-breaking threshold \citep[e.g.][]{cortet24turbIGW}.

To account for the gradual shift of $\omgpeak/\Nmax$ with increasing $\RaT$, 
we generalize the triad identified in Sec.~\ref{sec:triad} and 
hypothesize that the dominant mode is forced by a triadic resonance 
between two unstable modes. 
These interacting modes differ by one in spherical harmonic degree 
and exhibit the lowest possible combination of radial orders to minimize 
dissipative effects, thereby yielding the
largest combined growth rate
--see Fig.~\ref{fig:res_cond}\textit{b} for an example with $\RaT=10^9$, $\Rinv=2.75$-- corresponding to 
$(\ell^{(1)},n^{(1)}=1)$ and 
$(\ell^{(2)}=\ell^{(1)}\pm1,n^{(2)}=2)$. 
Based on our previous analysis, we further assume that these modes have a degree close to that of the fastest growing mode, such that $\ell^{(1)}\approx \ell^{(2)}\approx \ell_\text{FG}$. Since $\ell_\text{FG} \gg 1$ for all the Rayleigh numbers considered in this study, the eigenfrequencies $\omega^{(1)}$ and $\omega^{(2)}$
are closely approximated by those of the corresponding neutral, diffusivity-free eigenmodes \eqref{eq:disp_relat} with a relative error falling below $1\%$, as shown in Fig.~\ref{fig:comp_cond_bess}.
The frequency difference can then be approximated by
\begin{equation}
\left|\omega^{(1)}-\omega^{(2)}\right|\approx\sqrt{\ell_\text{FG}(\ell_\text{FG}+1)}\Nmax\left|\dfrac{1}{\alpha_{\ell_\text{FG},1}}-\dfrac{1}{\alpha_{\ell_\text{FG},2}}\right|\,.
\end{equation}
The asymptotic expansions of the first zeros of spherical Bessel functions in the limit of $\ell \gg 1$ --see \eqref{eq:watson}-- allows to approximate the above expression by
\begin{equation}\label{eq:omg_3}
     \omgpeak= \omega^{(3)} = \left|\omega^{(1)}-\omega^{(2)}\right|\approx \left(a_{1,2}-a_{1,1}\right)\Nmax
    \ell^{-2/3}_\text{FG},
\end{equation}
where $a_{2,1}-a_{1,1}\approx 1.389$ is a constant related to the asymptotic expansion of the zeros of Bessel functions \citep[see][his Tab.~3]{Olver51}.

To examine the validity of this scaling behavior, Fig.~\ref{fig:omega_peak}(\textit{a}) shows the normalized frequency of the dominant IGM of degree $\ell=1$, $\omgpeak/\Nmax$ as a function of the degree of the fastest growing mode, $\ell_\text{FG}$, for all the numerical simulations with $\overline{E_K^1}/\overline{E_K} > 0.5$.
The best-fit to the data yields $\omgpeak/\Nmax \approx 0.69\, \ell_\text{FG}^{-0.55}$, reasonably close to the theoretical scaling \eqref{eq:omg_3}.
The values of $\omgpeak$ actually form a discrete set, explaining some of the scatter visible 
in Fig.~\ref{fig:omega_peak}(\textit{a}). This is particularly obvious for simulations with $\RaT \leq 10^8$, for which the dominant IGM corresponds to low radial order --$n=[2,3]$, see Fig.~\ref{fig:nrj_sat}--, such that a change in $\widehat{n}$ results in a significant frequency jump in $\omgpeak$ (e.g. the two squares in Fig.~\ref{fig:omega_peak}\textit{a}).  In addition, the values of $\omgpeak$ are also altered by the deviations of the mean temperature and composition profiles from the purely conducting state, which increase as $\Rinv$ decreases.
This effect which cannot be accounted for by the  derivation above based on the dispersion relation of the diffusivity-free IGMs also explains part of the deviation from the theoretical scaling.

Figure~\ref{fig:omega_peak}(\textit{a}) also shows that $\ell_\text{FG}$ features a stronger dependence on the Rayleigh number than on the inverse density ratio. Indeed, for a given $\RaT$, we observe a modest increase of $\ell_\text{FG}$ on decreasing $\Rinv$ on the order of a few percent (see the seventh column in Tab.~\ref{tab:results} for tabulated values). We can hence safely assume that $\ell_\text{FG} \sim \ell_c \sim \RaT^{1/4}$, which yields
\begin{equation}\label{eq:omgpeak_RaT}
\omgpeak/\Nmax  \sim \RaT^{-1/6}\,.
\end{equation}
Despite the data scatter discussed above, Fig.~\ref{fig:omega_peak}(\textit{b}) illustrates that our numerical simulations decently adhere to this scaling law. The best-fit to the data indeed yields $\omgpeak/\Nmax \approx1.29\, \RaT^{-0.14}$, a scaling exponent quite close to $-1/6$.

\subsection{Onset of convection}

\begin{figure*}
    \includegraphics[width=.7\textwidth]{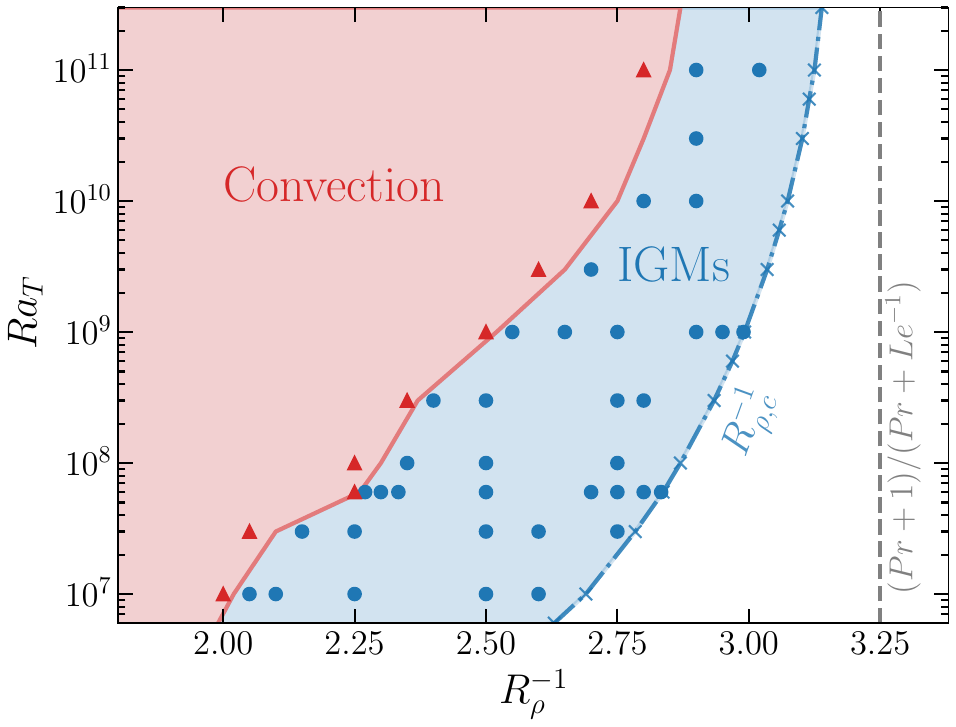}
    \caption{Location of the $\nsims$ nonlinear simulations conducted in this study (blue dots) in the $(\RaT,\Rinv)$ parameter space. The dashed vertical line corresponds to the onset of oscillatory double-diffusive convection in planar geometry given in Eq.~\eqref{eq:range_intro}. The dot-dashed line locates the actual onset of the instability in spherical geometry. The solid red line marks the tentative limit which defines the threshold of convection: when the 
    inverse 
    density ratio falls below this line, a convective core nucleates and grows with time (red triangles), a physical phenomenon which will be extensively discussed in a follow-up study.}
    \label{fig:regimes}
\end{figure*}

Figure~\ref{fig:regimes} shows a regime diagram which locates the $\nsims$ simulations conducted in this study in the $(\RaT,\Rinv)$ parameter space. 
Increasing the Rayleigh number not only shifts the onset toward larger inverse density ratio --as discussed earlier in Fig.~\ref{fig:scalings_seuil}-- but also gradually narrows the density ratio range over which the semi-convective instability operates as a mixture of internal gravity modes (blue dots). For a given Rayleigh number, there is a minimum inverse density ratio below which convective motions start to develop at the center of the sphere. Upward pointing triangles in Fig.~\ref{fig:regimes} denote numerical simulations in which convection sets in; a comprehensive characterization of this regime is deferred to a companion publication.  

\begin{figure*}
    \includegraphics[width=\linewidth]{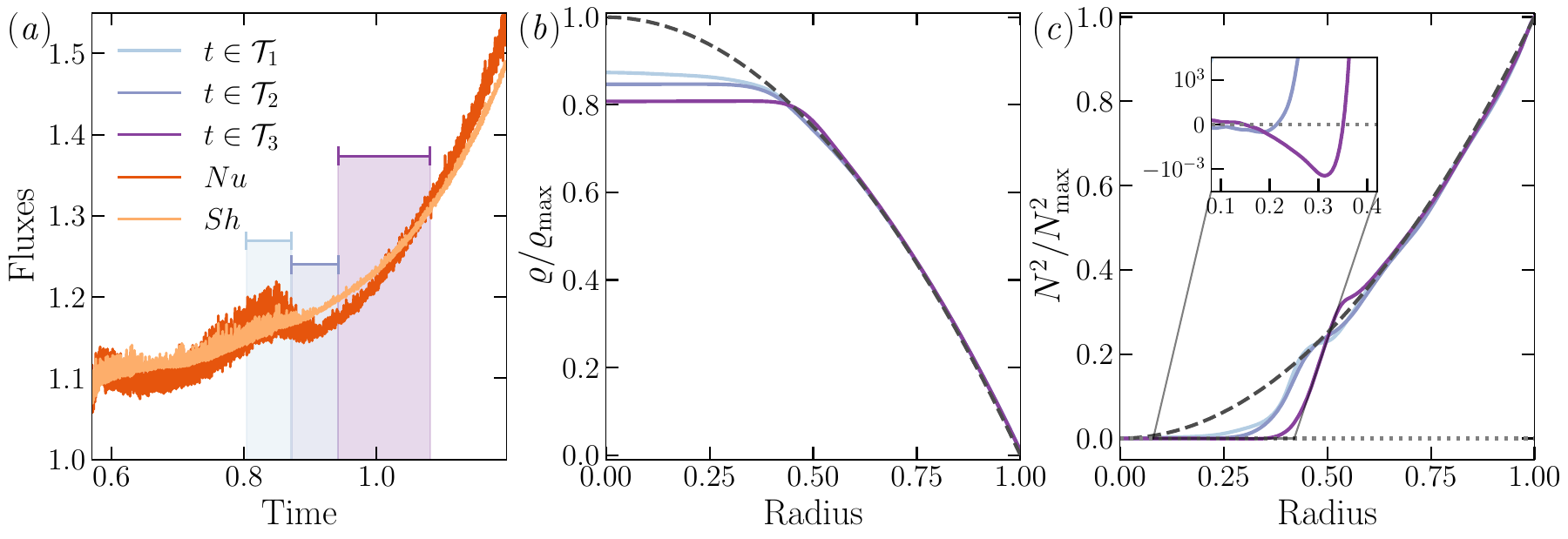}
    \caption{(\textit{a}) Time evolution of the Nusselt and Sherwood numbers defined in Eq.~\eqref{eq:nuss_sherwood} for a simulation with $\RaT=10^9,\ \Rinv=2.5$. The colored spans correspond to the time-averaging windows considered in the subsequent panels. (\textit{b}) Normalized spherically-symmetric density profiles as a function of radius, time-averaged over three consecutive time windows. (\textit{c}) Corresponding radial profiles of the normalized spherically-symmetric squared Brunt-Väisälä frequency. In panels (\textit{b}) and (\textit{c}), 
    the dashed lines corresponds to the conductive state. The inset in panel (\textit{c}) highlights the sign changes of $N^2/\Nmax^2$ for $r<0.4$.}
    \label{fig:mean_states}
\end{figure*}

The solid red line in Fig.~\ref{fig:regimes} marks the tentative boundary of the IGM regime, which will be the focus of the forthcoming analysis.
An illustration of the transition between IGMs and convection is displayed in Fig.~\ref{fig:mean_states} for a simulation with $\RaT=10^9$ and $\Rinv=2.5$, which corresponds to the triangle with $\RaT=10^9$ in Fig.~\ref{fig:regimes}. Panel (\textit{a}) shows the time evolution of the Nusselt and Sherwood number. Up to $t\approx 0.9$, 
both fluxes exhibit rapid variations attributed to internal gravity modes --the lower bound of their periods being $2\pi/\Nmax \approx 9\times 10^{-5}$-- superimposed on a gradual  $10\%$ ramp-up occurring over a much longer timescale of $\approx 30\%$ of the viscous time. Beyond $t\approx 0.9$, the time series show a pronounced slope break, with both $Nu$ and $Sh$ now growing at a much faster rate.
To characterize the changes which occur around this critical time, we introduce three consecutive time windows $\mathcal{T}_{1,2,3}$, 
highlighted by the three shaded area in Fig.~\ref{fig:mean_states}, over which 
the time-averaged spherically symmetric profiles are evaluated.
Panels (\textit{b}) and (\textit{c}) respectively show the corresponding radial profiles of normalized density $\varrho/\varrho_\text{max}$ and squared Brunt-Väisälä frequency $N^2/\Nmax^2$. In both panels, the dashed line corresponds to the motionless conductive profiles.
The deviation from the conductive state mostly occurs in the innermost $30-40\%$ radius, where the density is almost constant. 
Until $t \approx 0.9$, the flow is indeed quite similar to that described in the previous section; the kinetic energy being dominated by a few degree $\ell=1$ gravity modes. Since the radial profiles of those modes peak near the sphere center --see e.g., Fig.~\ref{fig:snaps} and the insets in Fig.~\ref{fig:nrj_sat}--, that is where the mean profiles deviate most from the conductive state, resulting in almost well-mixed profiles. A closer inspection of the inset in Fig.~\ref{fig:mean_states}(\textit{c}) also reveals that the radial profiles of the Brunt-Väisälä frequency becomes marginally negative up to $r\approx 0.2$ for the time interval $\mathcal{T}_2$ and up to $r\approx 0.35$ for the subsequent time window $\mathcal{T}_3$. A necessary condition for the growth of convective modes is therefore met.

\begin{figure*}
      \includegraphics[width=\linewidth]{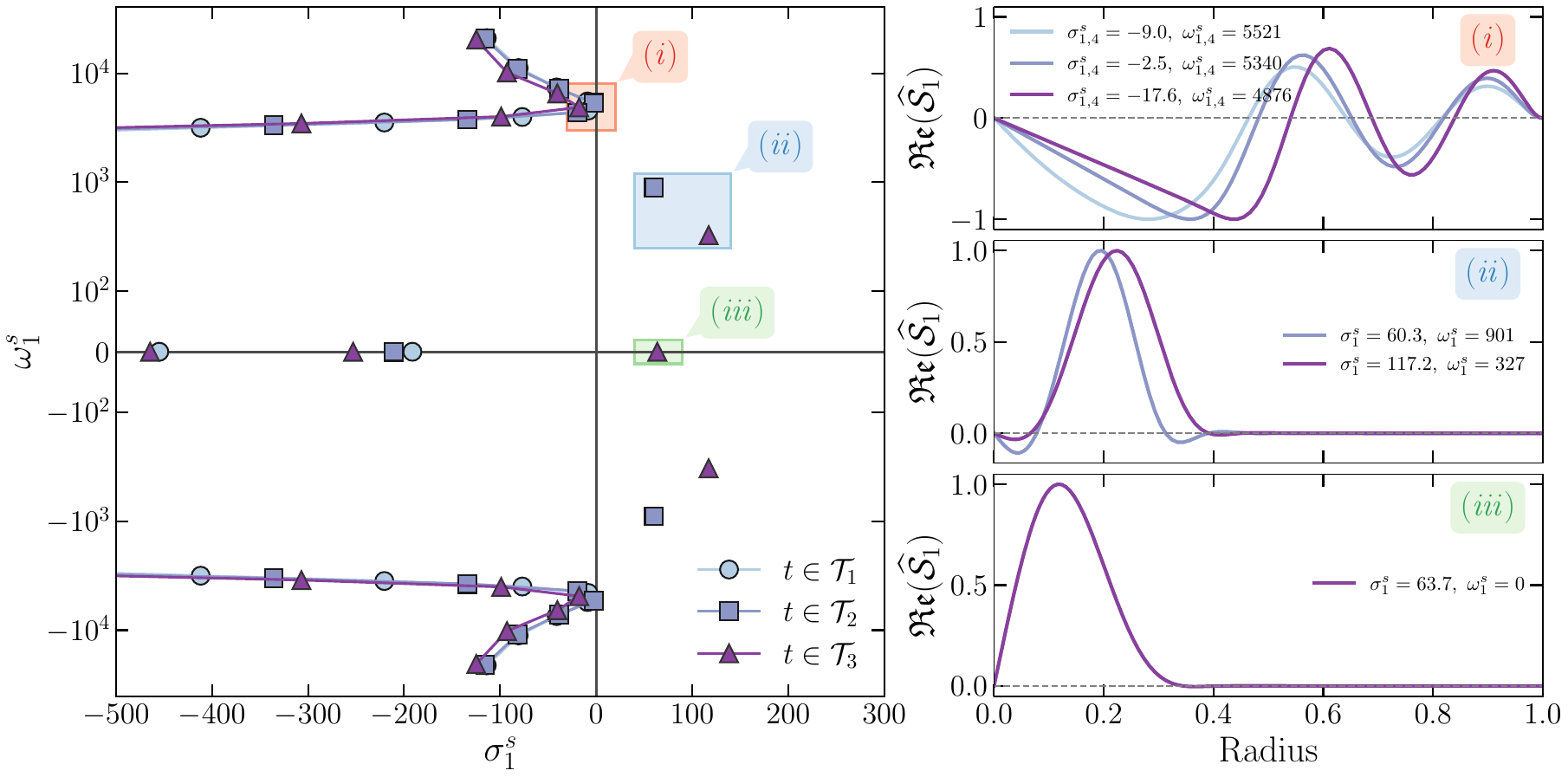}
  \caption{\textit{Left:} Eigenvalues of Eq.~\eqref{eq:generalised_eigv_prob} for $\ell=1$ represented in the complex plane 
  computed about three different  mean radial profiles $(\tmean,\ximean)$  
  time-averaged over the three successive time windows $\mathcal{T}_{1,2,3}$ 
  defined in Fig.~\ref{fig:mean_states} for the simulation with $\RaT=10^9$, $\Rinv=2.5$. 
  Only the modes with $\sigma^s_{1} > -500$ have been retained. Colored 
  solid lines correspond to stable internal gravity modes with 
  $\sigma^s_{1,n}<0$, 
  for which $|\omega^s_{1,n}|$ decreases with increasing radial order $n$. Eigenmodes highlighted in the colored boxed are illustrated in the right panels by their corresponding eigenfunctions $\mathfrak{Re}\left[\widehat{\pol}_1(r)\right]$.}
  \label{fig:eigen_conv}
\end{figure*}

In order to analyse this result on a more quantitative ground, we conduct three linear stability analyses by solving the generalized eigenvalue problem \eqref{eq:generalised_eigv_prob} about the mean spherically symmetric profiles $(\tmean,\ximean)$ computed over the three consecutive time windows $\mathcal{T}_{1,2,3}$. The left panel in Fig.~\ref{fig:eigen_conv} shows the eigenvalues of degree $\ell=1$ in the complex plane, while the right panels highlights the radial profiles of the poloidal potential for selected eigenmodes.

For the first time interval $\mathcal{T}_1$, the eigenvalues (light blue disks in Fig.~\ref{fig:eigen_conv}) form two branches of complex conjugate solutions corresponding to the internal gravity modes. All of these modes exhibit negative growth rates --they are linearly stable-- and their frequencies decrease in absolute value with radial order $n$. The least-damped mode corresponds to an IGM with $n=4$, whose poloidal eigenfunction is highlighted in panel (\textit{i}). Non-oscillatory eigenmodes with $\omega_1=0$ are also solutions of Eq.~\eqref{eq:generalised_eigv_prob}; they correspond to global convective modes and are all linearly stable for $t\in \mathcal{T}_1$. For the next time window, $\mathcal{T}_2$ (dark blue squares in Fig.~\ref{fig:eigen_conv}), the branches corresponding to internal gravity modes appear structurally similar, even though their frequencies, growth rates, and corresponding eigenfunctions have all been slightly shifted compared to the previous time window.
The main difference stems from the emergence of a pair of complex-conjugate unstable eigenmodes with nonzero eigenfrequencies. 
An examination of the corresponding poloidal eigenfunction (panel \textit{ii}) reveals 
that this oscillatory mode is mostly confined to the innermost $40\%$ radius, which 
matches with the regions where the Brunt-Väisälä frequency has been found to become negative 
(see Fig.~\ref{fig:mean_states}\textit{c}). This eigenmode can be interpreted as a degree 
$\ell=1$ oscillatory convective mode. 
Finally, at latter times $t \in \mathcal{T}_3$ (purple triangles in Fig.~\ref{fig:eigen_conv}), in 
addition to the previous modes, an unstable, non-oscillatory eigenmode emerges. Its 
poloidal eigenfunction (panel \textit{iii}) resembles those of the oscillatory modes shown 
in panel (\textit{ii}); it corresponds to the fundamental non-oscillating
convective mode which grows in the central regions of the sphere. 
The growth of the convective mode 
leads to a rapid increase of both $Nu$ and $Sh$ 
(Fig.~\ref{fig:mean_states}\textit{a}), as well as a gradual erosion of the surrounding 
envelope; processes that will be examined in more details in a companion study.

\section{Summary and conclusions}
\label{sec:conclu}
The objective of this study was to investigate semi-convection, also termed oscillatory-double diffusive convection, in a non-rotating ball, in order to characterize the various instability regimes and the influence of the spherical geometry on the instabilities. In this first publication, we have focused on the regime where internal gravity modes develop  but do not lead to the formation of thermohaline staircases, the so-called ``non-layered regime'' studied by \citet{moll_effect_2017} in local unbounded Cartesian models. 
To do so, we have conducted a systematic parameter study of $\nsims$ nonlinear simulations with fixed Prandtl and Lewis numbers of $Pr=0.3$ and $Le=10$ varying the thermal Rayleigh number $\RaT$ from $10^{7}$ to $10^{11}$ and the inverse density ratio $\Rinv$ from $2$ to $13/4$. 

A linear stability analysis has revealed that semi-convection in the ball sets in as an internal gravity mode, with a radial structure and eigenfrequency $\omega_c$   well accounted for by the analytical solution of diffusivity-free gravity modes. 
With increasing $Ra_T$,  the angular frequency $\omega_c$ approaches the value of the Brunt-Väisälä frequency at the outer radius $\Nmax$, and the spherical harmonic degree of the onset mode follows the scaling $\ell_c \sim \RaT^{1/4}$, matching the planar asymptotic regime prediction \cite{Baines1969}.
The critical density ratio varies by over $15\%$ across the five orders of magnitude in $Ra_T$ explored in this study. Although consistently lower than the Cartesian asymptotic value of $13/4$ \citep{veronis1965finite}, the critical density ratio exhibits a slow convergence toward this limit for $\RaT > 10^{10}$.

Beyond onset, once the local Reynolds number based on the scale of the most unstable gravity mode exceeds $\mathcal{O}(1)$, the flow saturates into a state where the spectrum is dominated by $\ell=1$ gravity modes, which can account for over $50\%$ of the total kinetic energy.
This result was unexpected, since the $\ell=1$ modes are linearly stable. To explain this behavior, we projected the flow onto biorthogonal sets of regular and adjoint eigenvectors, allowing us to accurately extract the time evolution of the energy contributions of individual gravity modes. We thus showed that the excitation of these large-scale modes stems from a triadic resonance between two linearly unstable, high-degree modes with $\ell^{(1)} = \ell^{(2)} \pm 1$  whose absolute frequency difference lies close to the eigenfrequency of a third mode with $\ell^{(3)}=1$. This mechanism is reminiscent to the so-called ``induced diffusion'' triadic interaction scenario introduced by \citet{McComas77}, where two high-frequency internal gravity waves interact with a third low-frequency one.
With increasing Rayleigh number, the saturated flow remains dominated by $\ell = 1$ modes, but their radial structure shifts toward higher radial wavenumbers.
Using the asymptotic properties of the zeros of spherical Bessel functions in the large-$\ell$ limit, we show that the eigenfrequency of the dominant degree-$1$ mode follows 
$\omgpeak/\Nmax \sim \RaT^{-1/6}$.

We thus find several similarities with the ``non-layered'' regime of semi-convection studied in Cartesian geometry by \citet{mirouh_new_2012} and \citet{moll2016new}, as the flow in the sphere saturates into large-scale gravity modes; a behavior also reported in local Cartesian simulations.
Conversely, we do not observe in spherical geometry the emergence of a global mean shear undergoing relaxation oscillations, as reported by \citet{moll2016new}. 
This discrepancy might be due to the limited aspect ratio of local Cartesian boxes compared to global spherical simulations. Clarifying this difference would however necessitate  a systematic study of the influence of the horizontal size on the onset of global shear in local Cartesian simulations.
To conclude on this point, we note that the semi-convective instability, being dominated by large-scale internal waves, shares several similarities with forced internal wave turbulence \citep[e.g.,][]{labarre2025wave}. Exploring this analogy could prove a promising avenue for future studies to better characterize the spectral distribution of energy.

The range of density ratios where the semi-convective instability manifests as a superposition of gravity modes shrinks with increasing thermal Rayleigh number as illustrated by the regime diagram shown in Fig.~\ref{fig:regimes}. For each $\RaT$, a convective core nucleates when the inverse density ratio falls below a critical value. Linear stability analyses conducted over consecutive timespans for a simulation just below this critical value show that the transition occurs when the local Brunt-Väisälä frequency becomes negative, which yields the growth of non-oscillatory convective modes near the sphere center. 
This sequence, in which oscillatory modes appear first and non-oscillatory
ones follow as the stratification of the core weakens, 
is akin to that described by \citet{huppert1976nonlinear}
in their linear analysis of a plane layer heated and salted from below, with
uniform background gradients. 
The analysis conducted by \citet{proctor81} in Cartesian geometry shows
that --depending on the values of $Pr$, $Le$ and $\RaT$-- finite-amplitude convection might occur for inverse
density ratios that exceed the critical value required to trigger infinitesimal oscillatory motions expressed in Eq.~\eqref{eq:range_intro}, forming a subcritical branch of semi-convection.
There may hence be a range of density ratios over which two bistable solutions could coexist
\citep{huppert1976nonlinear}. 
Practically, this would imply that convective solutions 
in the semi-convective ball might exist beyond the boundary drawn in red in Fig.~\ref{fig:regimes}. 
Assessing the existence of such a subcritical convective branch would require
a systematic analysis of how initial conditions influence the nature of the saturated state, 
 a task that goes beyond the scope of the present study.

Notwithstanding the open question of bistability, 
convection always sets in below 
a certain inverse density ratio. Initially confined to the central regions, convective 
motions gradually erode the stratified envelope.
This physical phenomenon will be the focus of a follow-up study dedicated to the convective instability in semi-convective spheres.



\begin{acknowledgments}
 Numerical computations were performed on the S-CAPAD/DANTE platform at IPGP.
  Figures have been generated using \texttt{matplotlib} \cite{Hunter2007} and
\texttt{paraview} (\url{https://www.paraview.org}). 
\end{acknowledgments}

\section*{Data Availability Statement}
The nonlinear simulations presented in this study have been computed using the open source \texttt{MagIC} code, available here \url{https://github.com/magic-sph/magic}.

\appendix
\section{Table of results}
\label{sec:master_table}
\begin{table*}
\caption{Table of model parameters and results. The total run time $t_\text{run}$ is expressed in viscous diffusion time. All simulations have $Pr=0.3$, $Le=10$.}
\renewcommand{\arraystretch}{0.6}
\begin{tabular}{rrrrrrrrrrrrr}
\toprule
$\RaT$ & $\Rinv$ & $Re$ & $\overline{Nu}-1$ & $\overline{Sh}-1$ & $\overline{E_K^1}/\overline{E_K}$ & $\ell_\text{FG}$ & $\ell_c$ & $\Rinvc$ & $\omega_c/N_\text{max}$ & $n_{r,\text{max}}$ & $\ell_\text{max}$ & $t_\text{run}$ \\
\midrule
$10^{7}$ & $2.60$ & $39.1$ & $1.41\times 10^{-2}$ & $1.51\times 10^{-2}$ & $0.001$ & $16$ & $15$  & $2.690$ & $0.760$ & $192$ & $64$ & $70.67$ \\
$10^{7}$ & $2.50$ & $59.9$ & $5.29\times 10^{-2}$ & $6.21\times 10^{-2}$ & $0.051$ & $16$ & $15$  & $2.690$ & $0.760$ & $192$ & $85$ & $3.30$ \\
$10^{7}$ & $2.25$ & $83.4$ & $1.37\times 10^{-1}$ & $1.68\times 10^{-1}$ & $0.475$ & $17$ & $15$  & $2.690$ & $0.760$ & $192$ & $106$ & $2.07$ \\
$10^{7}$ & $2.10$ & $106.7$ & $2.18\times 10^{-1}$ & $2.81\times 10^{-1}$ & $0.607$ & $18$ & $15$  & $2.690$ & $0.760$ & $192$ & $106$ & $3.57$ \\
$10^{7}$ & $2.05$ & $111.7$ & $2.39\times 10^{-1}$ & $3.32\times 10^{-1}$ & $0.573$ & $18$ & $15$  & $2.690$ & $0.760$ & $160$ & $85$ & $7.08$ \\
\midrule
$3\times 10^{7}$ & $2.75$ & $25.4$ & $2.46\times 10^{-3}$ & $2.67\times 10^{-3}$ & $0.003$ & $21$ & $21$  & $2.784$ & $0.801$ & $192$ & $64$ & $9.20$ \\
$3\times 10^{7}$ & $2.60$ & $66.0$ & $4.27\times 10^{-2}$ & $4.97\times 10^{-2}$ & $0.073$ & $23$ & $21$  & $2.784$ & $0.801$ & $192$ & $85$ & $3.61$ \\
$3\times 10^{7}$ & $2.50$ & $78.8$ & $7.13\times 10^{-2}$ & $8.33\times 10^{-2}$ & $0.282$ & $23$ & $21$  & $2.784$ & $0.801$ & $192$ & $85$ & $2.18$ \\
$3\times 10^{7}$ & $2.25$ & $112.5$ & $1.57\times 10^{-1}$ & $1.89\times 10^{-1}$ & $0.571$ & $25$ & $21$  & $2.784$ & $0.801$ & $192$ & $128$ & $1.49$ \\
$3\times 10^{7}$ & $2.15$ & $154.3$ & $1.90\times 10^{-1}$ & $2.40\times 10^{-1}$ & $0.751$ & $25$ & $21$  & $2.784$ & $0.801$ & $192$ & $128$ & $1.45$ \\
\midrule
$6\times 10^{7}$ & $2.83$ & $10.5$ & $2.65\times 10^{-4}$ & $2.78\times 10^{-4}$ & $0.000$ & $25$ & $25$  & $2.837$ & $0.819$ & $192$ & $106$ & $18.40$ \\
$6\times 10^{7}$ & $2.80$ & $34.1$ & $3.13\times 10^{-3}$ & $3.34\times 10^{-3}$ & $0.003$ & $26$ & $25$  & $2.837$ & $0.819$ & $192$ & $106$ & $3.40$ \\
$6\times 10^{7}$ & $2.75$ & $59.3$ & $1.56\times 10^{-2}$ & $1.71\times 10^{-2}$ & $0.032$ & $26$ & $25$  & $2.837$ & $0.819$ & $192$ & $106$ & $5.08$ \\
$6\times 10^{7}$ & $2.70$ & $67.4$ & $2.81\times 10^{-2}$ & $3.12\times 10^{-2}$ & $0.111$ & $27$ & $25$  & $2.837$ & $0.819$ & $192$ & $106$ & $2.02$ \\
$6\times 10^{7}$ & $2.50$ & $98.6$ & $7.72\times 10^{-2}$ & $8.78\times 10^{-2}$ & $0.500$ & $29$ & $25$  & $2.837$ & $0.819$ & $192$ & $106$ & $2.64$ \\
$6\times 10^{7}$ & $2.33$ & $156.6$ & $1.69\times 10^{-1}$ & $1.97\times 10^{-1}$ & $0.730$ & $30$ & $25$  & $2.837$ & $0.819$ & $192$ & $106$ & $2.90$ \\
$6\times 10^{7}$ & $2.30$ & $166.7$ & $1.86\times 10^{-1}$ & $2.22\times 10^{-1}$ & $0.734$ & $30$ & $25$  & $2.837$ & $0.819$ & $192$ & $106$ & $3.05$ \\
$6\times 10^{7}$ & $2.27$ & $173.9$ & $1.97\times 10^{-1}$ & $2.42\times 10^{-1}$ & $0.719$ & $31$ & $25$  & $2.837$ & $0.819$ & $192$ & $106$ & $4.26$ \\
\midrule
$10^{8}$ & $2.75$ & $78.0$ & $2.42\times 10^{-2}$ & $2.68\times 10^{-2}$ & $0.066$ & $31$ & $29$  & $2.870$ & $0.834$ & $192$ & $85$ & $2.53$ \\
$10^{8}$ & $2.50$ & $125.3$ & $8.32\times 10^{-2}$ & $9.53\times 10^{-2}$ & $0.550$ & $34$ & $29$  & $2.870$ & $0.834$ & $192$ & $128$ & $3.96$ \\
$10^{8}$ & $2.35$ & $198.3$ & $1.73\times 10^{-1}$ & $1.98\times 10^{-1}$ & $0.796$ & $35$ & $29$  & $2.870$ & $0.834$ & $256$ & $128$ & $2.21$ \\
\midrule
$3\times 10^{8}$ & $2.80$ & $97.8$ & $3.11\times 10^{-2}$ & $3.28\times 10^{-2}$ & $0.222$ & $42$ & $39$  & $2.934$ & $0.861$ & $192$ & $128$ & $2.13$ \\
$3\times 10^{8}$ & $2.75$ & $113.3$ & $3.91\times 10^{-2}$ & $4.13\times 10^{-2}$ & $0.307$ & $43$ & $39$  & $2.934$ & $0.861$ & $192$ & $170$ & $0.94$ \\
$3\times 10^{8}$ & $2.50$ & $214.2$ & $1.14\times 10^{-1}$ & $1.28\times 10^{-1}$ & $0.796$ & $47$ & $39$  & $2.934$ & $0.861$ & $256$ & $128$ & $1.18$ \\
$3\times 10^{8}$ & $2.40$ & $256.8$ & $1.32\times 10^{-1}$ & $1.56\times 10^{-1}$ & $0.856$ & $48$ & $39$  & $2.934$ & $0.861$ & $256$ & $128$ & $1.56$ \\
\midrule
$10^{9}$ & $2.99$ & $14.5$ & $8.84\times 10^{-5}$ & $9.6\times 10^{-5}$ & $0.000$ & $52$ & $52$  & $2.992$ & $0.886$ & $256$ & $128$ & $4.08$ \\
$10^{9}$ & $2.95$ & $83.2$ & $4.75\times 10^{-3}$ & $5.05\times 10^{-3}$ & $0.008$ & $54$ & $52$  & $2.992$ & $0.886$ & $256$ & $128$ & $2.16$ \\
$10^{9}$ & $2.90$ & $119.4$ & $1.70\times 10^{-2}$ & $1.79\times 10^{-2}$ & $0.131$ & $56$ & $52$  & $2.992$ & $0.886$ & $256$ & $128$ & $1.38$ \\
$10^{9}$ & $2.75$ & $174.8$ & $4.66\times 10^{-2}$ & $5.02\times 10^{-2}$ & $0.669$ & $61$ & $52$  & $2.992$ & $0.886$ & $256$ & $128$ & $0.82$ \\
$10^{9}$ & $2.65$ & $221.7$ & $6.34\times 10^{-2}$ & $6.92\times 10^{-2}$ & $0.711$ & $64$ & $52$  & $2.992$ & $0.886$ & $256$ & $128$ & $0.31$ \\
$10^{9}$ & $2.55$ & $273.4$ & $8.13\times 10^{-2}$ & $9.52\times 10^{-2}$ & $0.751$ & $66$ & $52$  & $2.992$ & $0.886$ & $256$ & $128$ & $1.72$ \\
\midrule
$3\times 10^{9}$ & $2.70$ & $308.9$ & $5.99\times 10^{-2}$ & $6.70\times 10^{-2}$ & $0.791$ & $85$ & $69$  & $3.035$ & $0.901$ & $320$ & $149$ & $0.73$ \\
\midrule
$10^{10}$ & $2.90$ & $284.0$ & $2.99\times 10^{-2}$ & $3.27\times 10^{-2}$ & $0.613$ & $107$ & $93$  & $3.074$ & $0.918$ & $384$ & $192$ & $0.38$ \\
$10^{10}$ & $2.80$ & $396.6$ & $4.77\times 10^{-2}$ & $5.34\times 10^{-2}$ & $0.775$ & $113$ & $93$  & $3.074$ & $0.918$ & $384$ & $192$ & $0.44$ \\
\midrule
$3\times 10^{10}$ & $2.90$ & $453.5$ & $3.36\times 10^{-2}$ & $3.72\times 10^{-2}$ & $0.695$ & $144$ & $123$  & $3.102$ & $0.932$ & $448$ & $213$ & $0.13$ \\
\midrule
$10^{11}$ & $3.02$ & $454.1$ & $1.95\times 10^{-2}$ & $1.87\times 10^{-2}$ & $0.597$ & $180$ & $170$  & $3.125$ & $0.945$ & $512$ & $256$ & $0.22$ \\
$10^{11}$ & $2.90$ & $754.1$ & $3.63\times 10^{-2}$ & $3.43\times 10^{-2}$ & $0.734$ & $198$ & $170$  & $3.125$ & $0.945$ & $640$ & $256$ & $0.10$ \\
\bottomrule
\end{tabular}
\label{tab:results}
\end{table*}
\section{Linearized equations}
\label{appendix:lin_eq}

We linearize Eqs.~\eqref{eq:syst_adim} about a spherically symmetric background 
state denoted by $(T_b,C_b)$ which solely depends on the radius $r$.
This reference state can either correspond to the conductive state $(T_c,C_c)$ 
or to a time and horizontally averaged state of a saturated direct numerical simulation $(\tmean,  \ximean)$. Using $g=r$ yields 
\begin{equation}\label{eq:lin_form_before_SH}
\left\lbrace
\begin{aligned}
        -\dadt{\nabla^2 \pol} &  = \frac{\RaT}{Pr} \plr{ \vartheta + \Rinv \xi}
        - \nabla^4 \pol\,, \\
    \disp \dt{\vartheta} & = r(\hlap \pol) \ddr{T_b}  + \frac{1}{Pr}\nabla^2 \vartheta\,,  \\
    \disp \dt{\xi}  & =  r(\hlap \pol) \ddr{C_b} + \frac{1}{Pr Le}\nabla^2 \xi \,,
\end{aligned}\right.
\end{equation}
where  $\hlap$ corresponds to the horizontal part of the Laplacian operator in spherical geometry, defined by
\begin{equation}
    \hlap = \frac{1}{r^2\sin\theta}\dadtheta{\plr{ \sin\theta\dadtheta }} + \frac{1}{r^2\sin^2\theta}\secdadphi \;.
\end{equation}
The linearized problem does not involve the toroidal potential $\tor$, which is only coupled to the poloidal potential $\pol$ through nonlinear terms.
We then expand the fields onto spherical harmonics $\Ylm$ such that 
\begin{equation}\label{eq:ylm_eigenfunc}
    \hlap\Ylm = - \frac{\ell(\ell + 1)}{r^2}\Ylm \:.
\end{equation}
This allows us to write
\begin{equation}\label{eq:rearanged_syst}
\left\lbrace
\begin{aligned}
         \dadt \nabla^2_\ell \pol_\lm & = \nabla_\ell^4 \pol_\lm - \frac{\RaT}{Pr}\plr{ \vartheta_\lm + \Rinv \xi_\lm}
         \;, \\
    \disp \dadt \vartheta_\lm & = \frac{1}{Pr} \nabla^2_\ell \vartheta_\lm - \ddr{T_b}\frac{\ell(\ell+1)}{r}\pol_\lm \;, \\
    \disp \dadt \xi_\lm & = \frac{1}{Pr Le}\nabla^2_\ell \xi_\lm - \ddr{C_b}\frac{\ell(\ell+1)}{r}\pol_\lm \;.
\end{aligned}\right.
\end{equation}
where 
\[
\nabla_\ell^2\equiv\secdadr + \frac{2}{r}\dadr -\frac{\ell(\ell+1)}{r^2}, \quad
\nabla_\ell^4\equiv\fourdadr +\dfrac{4}{r}\dfrac{\partial^3}{\partial r^3}
- 2\frac{\ell(\ell+1)}{r^2} \secdadr +
\frac{\ell(\ell+1)}{r^2}\left[\frac{\ell(\ell+1)}{r^2}-\dfrac{2}{r^2}\right]\,.
\]
This set of equations is independent of the spherical harmonic order $m$.
Seeking solutions of the form $(\pol_\lm,\vartheta_\lm,\xi_\lm)=(\widehat{\pol}_\ell,\widehat{\vartheta}_\ell,\widehat{\xi}_\ell)(r)\exp(\lambda_\ell t)$,
with $\lambda_\ell \in \mathbb{C}$, we obtain 
\begin{equation}\label{eq:sys_lin}
\left\lbrace
\begin{aligned}
  \lambda_\ell \nabla^2_\ell \widehat{\pol}_\ell & = \nabla_\ell^4 \widehat{\pol}_\ell - \frac{\RaT}{Pr}\plr{ \widehat{\vartheta}_\ell + \Rinv \widehat{\xi}_\ell} \;, \\
    \disp \lambda_\ell \widehat{\vartheta}_\ell & = \frac{1}{Pr} \nabla^2_\ell \widehat{\vartheta}_\ell - \ddr{T_b}\frac{\ell(\ell+1)}{r}\widehat{\pol}_\ell \;, \\
    \disp \lambda_\ell \widehat{\xi}_\ell & = \frac{1}{Pr Le}\nabla^2_\ell \widehat{\xi}_\ell - \ddr{C_b}\frac{\ell(\ell+1)}{r}\widehat{\pol}_\ell \;,
    \end{aligned}\right. 
\end{equation}
which we write compactly as $\mathcal{A}_\ell\Psi_\ell=\lambda_\ell\mathcal{B}_\ell\Psi_\ell$, with
$\Psi_\ell=(\widehat{\pol}_\ell,\widehat{\vartheta}_\ell,\widehat{\xi}_\ell)$,
$\mathcal{B}_\ell=\mathrm{diag}(\nabla_\ell^2,1,1)$, and $\mathcal{A}_\ell$ the linear differential operator
defined by the right-hand side of Eq.~\eqref{eq:sys_lin}.
Equation~\eqref{eq:sys_lin} is supplemented by the boundary conditions
\begin{equation}
\widehat{\pol}_\ell = \ddr{\widehat{\pol}_\ell} = \ddr{\widehat{\vartheta}_\ell}=
\ddr{\widehat{\xi}_\ell} = 0 \quad \mbox{at }r=1,
\label{eq:BC_lin}
\end{equation}
which follow from Eq.~\eqref{eq:BC_adim}. 

We discretize  Eqs.~\eqref{eq:sys_lin}--\eqref{eq:BC_lin} in radius using a Chebyshev collocation method implemented in the Linear Solver Builder
({\tt LSB}) \citep{valdettaro_convergence_2006}. 
This yields the
generalized eigenvalue problem of Sec.~\ref{sec:onset},
\begin{equation}
    \mathsfbi{A}_\ell \mathbf{\Psi}_\ell = \lambda_\ell \mathsfbi{B}_\ell \mathbf{\Psi}_\ell \;, 
    \label{eq:gen_eigv_prob_annexe}
\end{equation}
where $\mathbf{\Psi}_\ell$ is the radially discretized state vector, and $\mathsfbi{A}_\ell$ and
$\mathsfbi{B}_\ell$ are the matrices representing $\mathcal{A}_\ell$ and $\mathcal{B}_\ell$.

\section{The adjoint formulation}
\label{sec:appendix_adjoint}

To formulate the adjoint problem of Eq.~\eqref{eq:sys_lin}, let us first adopt the following inner product
\begin{equation}
\langle \vec{X}, \vec{Y} \rangle = \int_0^1 \vec{X}^\dagger \vec{Y} r^2 \dd r,
\end{equation}
where $\vec{X}$ and $\vec{Y}$ are three-component functions of $r$ and $\dagger$ denotes the Hermitian conjugate. The adjoint of an operator $\mathcal{A}$, denoted $\mathcal{A}^\dagger$, is then defined 
as
\begin{equation}
\langle \vec{X},\mathcal{A}\vec{Y}\rangle = \langle \mathcal{A}^\dagger \vec{X},\vec{Y} \rangle\,,
\end{equation}
for all such $\vec{X}$ and $\vec{Y}$. 
Using Green's formula for integration by parts
\begin{equation}
\int_\mathcal{V} f\nabla^2 g \dd V = \int_\mathcal{V} g \nabla^2 f \dd V +
\int_{S}\left(f\dfrac{\partial g}{\partial r} - g\dfrac{\partial f}{\partial r}\right)_{r=1}\dd{S}, 
\label{eq:green}
\end{equation}
allows us to derive the following adjoint problem of Eqs.~\eqref{eq:lin_form_before_SH}
\begin{equation}\label{eq:adj_before}
\left\lbrace
\begin{aligned}
        -\dadt{\nabla^2 \pol^\text{adj}} &  = -r(\hlap \vartheta^\text{adj})\ddr{T_b}
        -r(\hlap \xi^\text{adj}) \ddr{C_b}         - \nabla^4 \pol^\text{adj}\,, \\
    \disp \dt{\vartheta^\text{adj}} & = -\frac{\RaT}{Pr} \pol^\text{adj} + \frac{1}{Pr}\nabla^2 \vartheta^\text{adj}\,,  \\
    \disp \dt{\xi^\text{adj}}  & = -\frac{\RaT\Rinv}{Pr} \pol^\text{adj}  
    + \frac{1}{Pr Le}\nabla^2 \xi^\text{adj} \,.
\end{aligned}\right.
\end{equation}
Following the same procedure as for the regular problem, we
expand the solutions onto spherical harmonics and seek solutions of the form
$(\pol^\text{adj}_\lm,\vartheta^\text{adj}_\lm,\xi^\text{adj}_\lm)=(\widehat{\pol}^\text{adj}_\ell,\widehat{\vartheta}^\text{adj}_\ell,\widehat{\xi}^\text{adj}_\ell)\exp(\lambda^*_\ell t)$, where $\lambda_\ell^*$ denotes the complex conjugate 
of the eigenvalue $\lambda_\ell$ of Eq.~\eqref{eq:sys_lin}. This yields
\begin{equation}\label{eq:sys_lin_adj}
\left\lbrace
    \begin{aligned}
    \lambda_\ell^* \nabla_\ell^2 \widehat{\pol}_\ell^\text{adj} &= \nabla_\ell^4 \widehat{\pol}_\ell^\text{adj} -\dfrac{\ell(\ell+1)}{r}\left[\dfrac{\mathrm{d}T_b}{%
\mathrm{d}r}\widehat{\vartheta}_\ell^\text{adj}+\dfrac{\mathrm{d}C_b}{\mathrm{d} r}\widehat{\xi}_\ell^\text{adj}\right] , \\
    \lambda_\ell^* \widehat{\vartheta}_\ell^\text{adj} & = \dfrac{1}{Pr}\nabla_\ell^2 \widehat{\vartheta}_\ell^\text{adj}-\dfrac{\RaT}{Pr}\widehat{\pol}_\ell^\text{adj} ,\\
    \lambda_\ell^* \widehat{\xi}_\ell^\text{adj} & =\dfrac{1}{Pr Le}\nabla_\ell^2 \widehat{\xi}_\ell^\text{adj} -\dfrac{\RaT \Rinv}{Pr} \widehat{\pol}_\ell^\text{adj} ,
    \end{aligned}\right.
\end{equation}
which forms the adjoint generalized eigenvalue problem
$\mathcal{A}^\dagger_\ell\Phi_\ell=\lambda_\ell^*\mathcal{B}^\dagger_\ell\Phi_\ell$, with
$\Phi_\ell=(\widehat{\pol}^\text{adj}_\ell,\widehat{\vartheta}^\text{adj}_\ell,\widehat{\xi}^\text{adj}_\ell)$.
Equation~\eqref{eq:sys_lin_adj} is supplemented by the boundary conditions
\begin{equation}
\widehat{\pol}^\text{adj}_\ell = \ddr{\widehat{\pol}^\text{adj}_\ell} = \ddr{\widehat{\vartheta}^\text{adj}_\ell}=
\ddr{\widehat{\xi}^\text{adj}_\ell} = 0 \quad \mbox{at }r=1,
\label{eq:BC_lin_adj}
\end{equation}
which come from the cancellation of the surface terms of Eq.~\eqref{eq:green}. 
The radial discretization of Eqs.~\eqref{eq:sys_lin_adj}--\eqref{eq:BC_lin_adj} 
yields the following
generalized  adjoint eigenvalue problem,
\begin{equation}
    \mathsfbi{A}^\dagger_\ell \mathbf{\Phi}_\ell = \lambda_\ell^* \mathsfbi{B}^\dagger_\ell \mathbf{\Phi}_\ell \;, 
    \label{eq:adjoint_generalised_eigv_prob_annexe} 
\end{equation}
where $\mathbf{\Phi}_\ell$ is the radially discretized adjoint state vector. Compared to the generalized problem \eqref{eq:gen_eigv_prob_annexe}, we note that $\mathsfbi{B}^\dagger_\ell=\mathsfbi{B}_\ell$.



\section{Diffusivity-free gravity modes in the unit ball}
\label{appendix:inviscid_modes}

\subsection{Dispersion relation}

We derive the dispersion relation of gravity modes in the full sphere, in the diffusivity-free limit of the set of Eqs.~\eqref{eq:syst_adim}.
In practice, this cancels the first terms on the right-hand side of
Eqs.~\eqref{eq:rearanged_syst}.
Applying a further time derivative to the poloidal-potential equation in \eqref{eq:rearanged_syst} yields
\begin{equation}\label{eq:second_time_derivation}
     \frac{\partial^2}{\partial t^2} \blr{\secdadr +\dfrac{2}{r}\dfrac{\partial }{\partial r}  - \frac{\ell(\ell+1)}{r^2} } \pol_\lm = - \frac{\RaT}{Pr} \dadt\plr{\vartheta_\lm+ \Rinv \xi_\lm}
     \;.
\end{equation}
Neglecting diffusive effects in the temperature and composition equations of \eqref{eq:rearanged_syst}, and considering fluctuations about the motionless conductive state ($T_b=T_c$, $C_b=C_c$), yields
\begin{equation}\label{eq:dadt_Tlm_xilm}
    \dfrac{\partial \vartheta_\lm}{\partial t} = -\ddr{T_c}\dfrac{\ell(\ell+1)}{r} \pol_\lm \quad \text{and} \quad
    \dfrac{\partial \xi_\lm}{\partial t} = -\ddr{C_c}\dfrac{\ell(\ell+1)}{r} \pol_\lm \;, 
\end{equation}
where $\dd T_c / \dd r = -\dd C_c / \dd r = -r$.
We then get
\begin{equation}\label{eq:substituted}
   \frac{\partial^2}{\partial t^2} \blr{\secdadr +\dfrac{2}{r}\dfrac{\partial}{\partial r} - \frac{\ell(\ell+1)}{r^2}} \pol_\lm = \frac{\RaT}{Pr}\plr{ \Rinv - 1 } \ell (\ell+1) \pol_\lm \;.
\end{equation}
As for the linear stability problem (Appendix~\ref{appendix:lin_eq}), the 
problem is degenerate in the spherical harmonic order $m$; we
use an ansatz of the form $\pol_{\ell m}= \widehat{\pol}_\ell (r) \exp(\iu \omega t)$ with $\omega \in \mathbb{R}$.
Using the maximum of the Brunt-V\"ais\"al\"a frequency $\Nmax$ defined in Eq.~\eqref{eq:bv_max}, we find
\begin{equation}\label{eq:lin_sl}
    \secddr{\widehat{\pol}_\ell}+\dfrac{2}{r} \ddr{\widehat{\pol}_\ell} +\dfrac{\ell(\ell+1)}{r^2}\plr{ \dfrac{\Nmax^2}{\omega^2}r^2-1} \widehat{\pol}_\ell=0\;.
\end{equation}
The solutions of this equation take the form of spherical Bessel functions, i.e.
\begin{equation}\label{eq:sph_bessel_funcs_general}
\widehat{\pol}_\ell(r)=\beta_1 j_\ell(\alpha r) + \beta_2 y_\ell(\alpha r),\quad \alpha \equiv \sqrt{\ell(\ell+1)}\dfrac{\Nmax}{\omega}\;,
\end{equation}
where $j_\ell(x)$ and $y_\ell(x)$ respectively denote the spherical Bessel functions of degree $\ell$ of the first and second kind 
\citep[][\S10.47]{Olver2010}. 
In the case of the unit ball, $\beta_2$ must vanish since the $y_\ell$ functions are not defined at the center $r=0$. The boundary condition at the external radius $r=1$ will then discretize the eigenfrequencies. 
In the case of a homogeneous Dirichlet boundary condition $\widehat{\pol}_\ell(r=1)=0$, the eigenfrequencies of the gravity modes in the full sphere are then expressed by 
\begin{equation}\label{eq:omega}
    \omega^B_{\ell, n} = \dfrac{\sqrt{\ell(\ell+1)}\Nmax}{\alpha_{\ell, n}}\,,
\end{equation}
where $\alpha_{\ell, n}$ denotes the $n$-th root of $j_\ell$ and the corresponding eigenfunction then reads
\begin{equation}\label{eq:eigenv}
    \widehat{\pol}_{\ell, n}(r) = j_\ell(\alpha_{\ell, n} r).
\end{equation}

\begin{figure*}
    \centering
    \includegraphics[width=\linewidth]{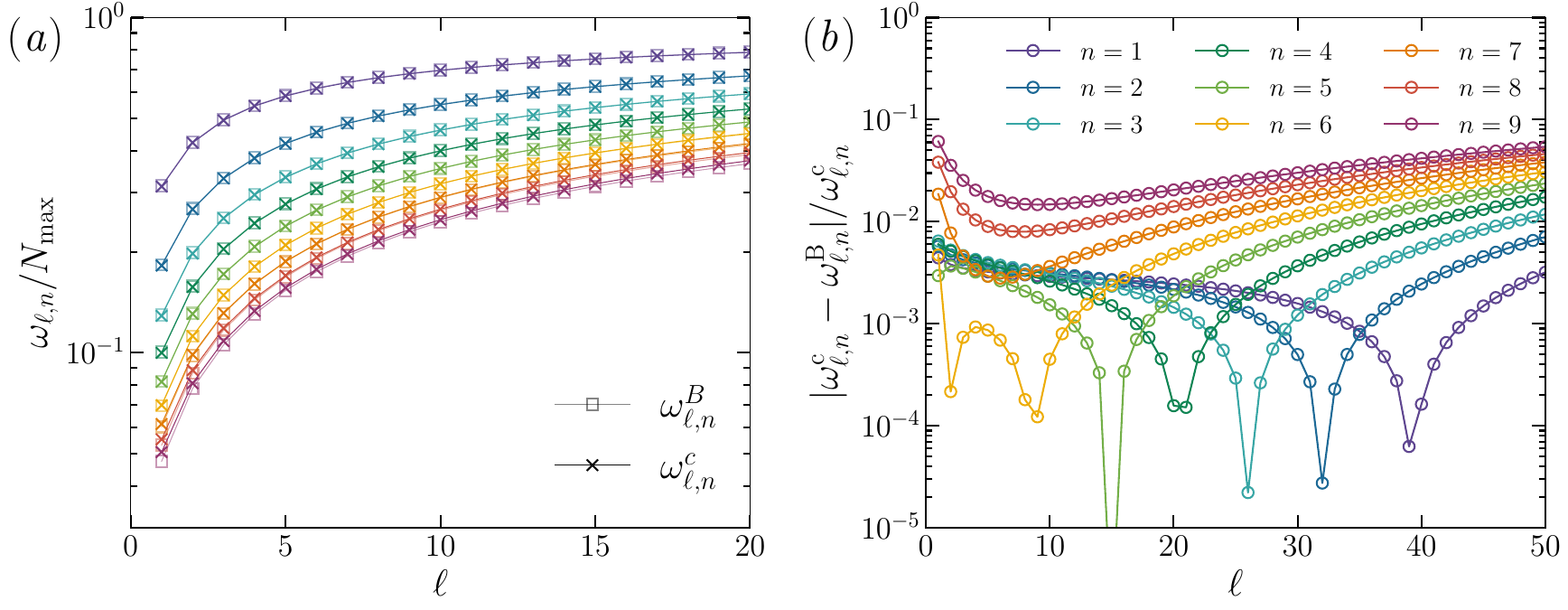}
    \caption{(\textit{a}) Eigenfrequencies of the diffusivity-free neutral internal gravity modes (open squares, $\omega_{\ell,n}^B$) and of the
    complete eigenvalue problem \eqref{eq:sys_lin} linearized against the conductive state (crosses, $\omega_{\ell,n}^c$) as a function of the spherical harmonic degree for a configuration with $\RaT=10^9$ and $\Rinv=2.992$. (\textit{b}) Absolute relative frequency difference between both sets of eigenfrequencies as a function of the spherical harmonic degree. In both panels, each colored solid lines corresponds to one given radial order $n$.}
    \label{fig:comp_cond_bess}
\end{figure*}

\begin{figure*}
    \centering
    \includegraphics[width=\linewidth]{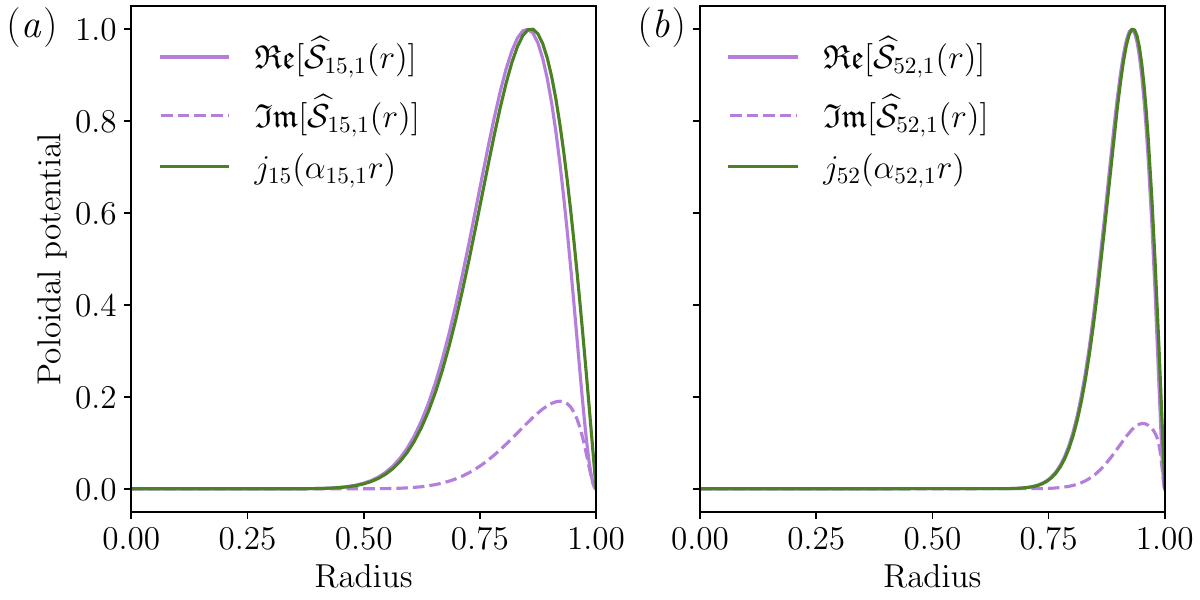}
    \caption{Comparison between the radial profile of the poloidal potential exact eigenvector computed with \texttt{LSB} (purple lines) and the analytical solution in the diffusivity-free limit (green lines). 
    In each panel, the solid (dashed) line corresponds to the real (imaginary) part of the eigenvector. For comparison purposes, the amplitude has been normalized by the maximum value of the real part of $\widehat{\pol}_{\ell,n}$. Left panel corresponds to $\RaT=10^7$, $Pr=0.3$, $R_\rho^{-1}=2.69$, $\ell=15$ and $n=1$, while the right panel corresponds to $\RaT=10^9$, $Pr=0.3$, $R_\rho^{-1}=2.992$, $\ell=52$ and $n=1$.}
    \label{fig:comp_onset}
\end{figure*}

To examine the relevance of the diffusivity-free approximation detailed above, we compare these
analytical eigenmodes with their counterparts computed with \texttt{LSB} when diffusive effects are included.
Figure~\ref{fig:comp_onset} compares two eigenvectors for the critical internal gravity mode with $\RaT=10^7$ (left panel) and with $\RaT=10^9$ (right panel). Diffusivity effects mostly come into play via the imaginary part of $\widehat{\pol}_\ell$ that is absent from the analytical solution devised in the diffusivity-free limit. The diffusivity-free mode is closer to the exact solution computed with  \texttt{LSB} for $\RaT=10^9$.

\subsection{Asymptotics}

In the limit of large spherical harmonic degrees $\ell \gg 1$ and low radial order $n \ll \ell$, 
an asymptotic expansion of the first zeros of the Bessel functions of the first kind, $J_\nu$, reads
\[
\alpha_{\ell,n} = \nu \sum_{k=0}^\infty \dfrac{a_{k,n}}{\nu^{2k/3}}\,,
\]
where the $a_{k,n}$ coefficients have been tabulated by \citet{Olver51} (his Table 3).
Since the conversion between Bessel and spherical Bessel functions simply
involves $\nu=\ell+1/2$, the first two terms of the asymptotic expansion of the first two zeros of the spherical Bessel functions in the limit $\ell \gg 1$, read
\begin{equation}
\alpha_{\ell,1} \approx \ell+\dfrac{1}{2} + a_{1,1} \left(\ell+\dfrac{1}{2}\right)^{1/3},\quad  
\alpha_{\ell,2} \approx \ell+\dfrac{1}{2} + a_{1,2} \left(\ell+\dfrac{1}{2}\right)^{1/3},
 \label{eq:watson}
\end{equation}
where $a_{1,1}\approx 1.8557571$ and $a_{1,2}\approx 3.2446076$ \citep{Olver51}.

This asymptotic expression implies that $\lim_{\ell\rightarrow\infty} \omega_{\ell,1} = \Nmax$.

\end{document}